\documentclass[aps,prx,reprint,superscriptaddress,twocolumn,amsmath,amssymb,longbibliography,floatfix]{revtex4-2}
\usepackage{amsmath,amssymb,mathrsfs,bm,braket,color,graphicx,comment,amsfonts}
\usepackage[colorlinks,linkcolor=blue,citecolor=blue,urlcolor=blue]{hyperref}
\usepackage[mathscr]{euscript}
\usepackage{physics}
\usepackage{xcolor}
\usepackage{bm}
\usepackage{orcidlink}
\usepackage{multirow}
\usepackage{microtype}
\usepackage[capitalise]{cleveref}
\usepackage{times}
\usepackage{printlen}

\begin{document}

\title{A symmetry-based principle for non-Hermitian Dirac cone flattening}

\author{Juan Pablo Esparza}
\affiliation{Departamento de F\'isica, Universidad T\'ecnica Federico Santa Mar\'ia, Casilla 110, Valpara\'iso, Chile}
\affiliation{Instituto de F\'isica, Pontificia Universidad Cat\'olica de Valpara\'iso, Avenida Universidad 331, Curauma, Valpara\'iso, Chile}

\author{Vladimir Juri\v ci\'c}\thanks{Corresponding author: vladimir.juricic@usm.cl}
\affiliation{Departamento de F\'isica, Universidad T\'ecnica Federico Santa Mar\'ia, Casilla 110, Valpara\'iso, Chile}

\date{\today}

\begin{abstract}
Tuning the velocity of a Dirac cone to zero, as at the magic angle of twisted bilayer graphene, is a central route to flat bands, and in Hermitian systems symmetry fixes how many parameters this requires. As flat bands are increasingly engineered in lossy and nonreciprocal platforms, the same count is now needed for non-Hermitian cones. Here we show that a non-Hermitian Dirac cone whose bands meet with independent eigenstates flattens if and only if its linear Hamiltonian is nilpotent in every momentum direction, so the velocity can vanish while the hopping term linear in momentum remains finite. Symmetry dictates the number of tuning conditions: the reverse hopping must be independent of the forward hopping or related to it in a way that lets two-hop return amplitudes cancel, whereas a relation that keeps them positive, as Hermiticity does, forces the velocity matrices to vanish. With independent hopping directions, flattening a Dirac point with $2s$ orbitals on each of two sublattices, with sublattice symmetry and real hopping blocks, requires $2s$ real conditions instead of $4s^2$; the symplectic transpose relation of class CI halves both counts, to $s$ and $2s^2$. For generic quadratic hopping, it also changes the residual dispersion from $r^{1+1/(4s)}$ to $r^{1+1/(2s)}$ at momentum distance $r$ from the Dirac point. Finally, we propose a honeycomb lattice that can test these predictions in platforms with tunable nonreciprocal hopping, such as active circuits.
\end{abstract}

\maketitle

\begin{figure*}[t]
\centering
\includegraphics[width=\textwidth]{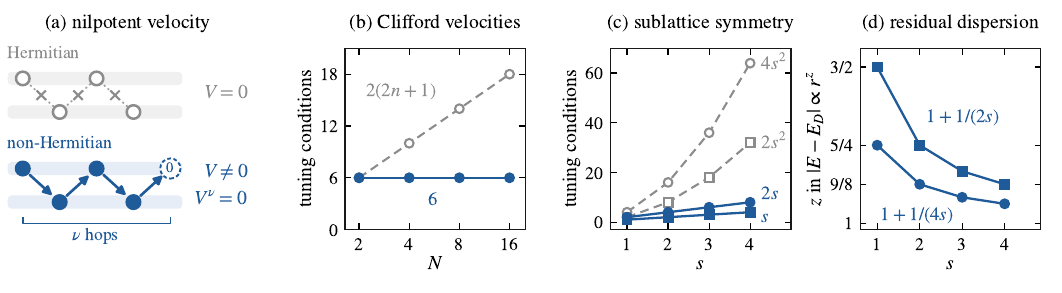}
\caption{Summary of the main results, see also Sec.~\ref{Sec:Key_results}. Blue: non-Hermitian; gray and dashed: Hermitian with the same orbitals and symmetries.
(a)~Cone flattening requires a nilpotent velocity operator [Eq.~\eqref{Eq:Nilpotency_criterion}]. Dots are orbital states on the two sublattices (upper and lower tracks). Hermitian flattening is ordinary: every linear hop is switched off (crosses), $V=0$. Non-Hermitian flattening can be exceptional: the linear hops (arrows) remain finite, but the last state reached is an orbital combination that the hopping misses, so the next hop gives zero (dashed circle) and every amplitude vanishes after $\nu$ steps.
(b)~Velocities built from $2n+1$ anticommuting Clifford matrices in $d=2$ [Eq.~\eqref{Eq:Clifford_nilpotency_criterion}]: the two-hop return is a scalar, $V^2=(\mathbf{c}\cdot\mathbf{c})I_N$ with $c_\alpha=\sum_ik_iv_{i,\alpha}$, so nilpotency forces $V^2=0$. Flattening costs six tuning conditions for every band number $N=2^n$, against $2(2n+1)$. For $N=2$ the counts coincide.
(c)~Dirac point with sublattice symmetry and $2s$ orbitals on each sublattice: the two-hop return $AB$ is a matrix [Eq.~\eqref{Eq:CI_square}] and can be nilpotent without vanishing [Eqs.~\eqref{Eq:CI_s_constraints} and~\eqref{Eq:Hermitian_trace}]. Tuning conditions: $2s$ against $4s^2$ for independent forward and reverse hoppings (circles), and $s$ against $2s^2$ for the class-CI relation of Eq.~\eqref{Eq:CI_NH_Constraint} (squares).
(d)~Exponent $z$ of the residual dispersion $|E-E_D|\propto r^{z}$ for generic quadratic hopping, with $E_D$ the energy of the Dirac point and $r$ the momentum distance from it [Eq.~\eqref{Eq:Residual_dispersion} and Appendix~\ref{App:Hopping_dispersion}]: $z=1+1/(4s)$ for independent hoppings and $z=1+1/(2s)$ under the class-CI relation. The eight-band model of Fig.~\ref{fig:paired_minimal} has $s=2$.
Counts and exponents were verified numerically for $s\leq3$ and $N\leq16$ (Appendices~\ref{App:Clifford} and~\ref{App:s_velocity}).}
\label{fig:summary}
\end{figure*}

\section{Introduction}

The study of perfectly flat bands, characterized by a vanishing kinetic energy throughout the entire Brillouin zone, has been one of the most active fronts of modern condensed matter physics~\cite{Bergholtz2013TopoloficalFB,Siddharth2013Fractional,Derzhko2015Strongly}. Among their remarkable features is the tendency towards the formation of strongly correlated phases of matter, with unconventional scaling laws and transport properties~\cite{Leykam2013FBStates,Peotta2015Superfluidity,Bouzerar2021Quantum,Kruchkov2023Quantum,Tian2023Evidence,Wen2025Thermal,Arora2025Quantum}. In this context, the most prominent example is twisted bilayer graphene (TBG), for which fine tuning of the relative twist angle between layers leads to the formation of almost zero-velocity Dirac fermions at the so-called magic angle $\theta\approx1.1$°~\cite{suarez2010flat,bistritzer2011moire}, giving rise to unconventional superconductivity~\cite{cao2018unconventional,oh2021evidence} and a plethora of exotic phases for different filling factors~\cite{cao2018correlated,choi2019electronic,sharpe2019emergent,choi2021correlation,xie2021fractional,lin2022spin}. Since the experimental realization of TBG, there have been enormous efforts in the search of alternative systems for which the fine tuning of control parameters could lead to the emergence of flat bands~\cite{Maimati2017CLS,Leykam2018Artificial,Maimati2019Universal,Maimati2021FBGenerator,Graf2021Designing,Danieli2024FBFine-tuning,Li2026Cluster-Decorated,Liang2026Topological}, both in solid state systems~\cite{Slot2017Experimental,Drost2017Topological,Zhang2019Nearly,Regnault2022Catalogue} and alternative platforms such as ultracold atoms~\cite{Li2022ABCaging,Zeng2023Observation,Sui2025Topologically,Li2025Engineering,Zhang2026Engineering} or exciton-polariton systems~\cite{Masumoto2012Exciton,Whittaker2018Exciton,Harder2020Exciton,Jin2025Exciton}, as much as for metamaterials such as photonic~\cite{Vicencio2015Observation,Mukherjee2015Observation,Xia2016Demonstration,Morvan2022Formation} and phononic lattices~\cite{Wu2016FBDegeneracy,Ma2021Acoustic,Shen2022Observing,Samak2024Direct}. 

Across all these platforms, dissipative effects can be taken into account by means of non-Hermitian (NH) quantum mechanics~\cite{El-Ganainy2018NHPhysics,Ashida2020NHPhysics,Bergholtz2021Exceptional}. In this framework, the Hermiticity constraint usually imposed onto the Hamiltonian is relaxed, leading to non-unitary evolution of the system by allowing the presence of complex-valued eigenvalues. In turn, the break of Hermiticity gives rise to many striking consequences, such as the existence of a biorthogonal set of eigenstates~\cite{Brody2014Biorthogonal,Kunst2018Biorthogonal} and the possibility of new topological phases, even in one dimension, due to the morphology of the complex plane, increasing the standard tenfold way classification~\cite{Altland1997Nonstandard} to a total of 38 symmetry classes~\cite{Bernard2002,Kawabata2019Symmetry}. Crucially, these features can manifest in unconventional phenomena with no analogue in the Hermitian case, such as the celebrated NH skin effect (NHSE), an anomalous accumulation of eigenstates strongly localized at the edges of the system with open boundary conditions~\cite{Martinez2018NHRobust,Yao2018Edge,Okuma2020Topological,Li2020CriticalNHSE,Li2022DynamicNHSE,Zhang2022Universal,Yoshida2024NHMSE,Ma2024NHCSE,Imura2026Quantum}. In many cases the emergence and robustness of these effects can be tied to the existence of exceptional points (EPs), singularities of the spectrum in the parameter space for which not only two or more eigenvalues coincide, but also the associated eigenstates coalesce~\cite{Heiss2004EPs,Heiss2012ThephysicsofEPs,Zhou2019ESs,Mandal2021Symmetry,Soleymani2022Chiral,Ding2022NHTopology,Li2026Exceptional_Deficency}.

The interplay between non-Hermiticity and flat band physics has been widely explored in the literature, both in model-specific studies~\cite{Ramezani2017NHInduced,Zyuzin2018FBinDDNHWSMs,Qi2018Defect,Zhang2019FBin2DOL,Jun2019FBInduced,Ding2021NHFlatbands,MartinezStrasser2023Topological,Jiang2024Exact} and general construction schemes~\cite{Leykam2017FlatBands,Maimati2021NHFBGenerator,Talkington2022Dissipation-induced,Marques2022Generalized,Banerjee2024NHTopology,Esparza2026Exceptional}. For instance, very recently it has been shown for a bipartite one-dimensional chain that the eigenstates forming the flat band can develop NHSE by means of a gap closing between dispersive and flat sectors of the spectrum, induced by a fine tuning of the parameters controlling the NH contribution of the Hamiltonian~\cite{Wang2026Observation,Wang2026Gap-tuned}. Another instance is the NH generalization of TBG, in which case the interplay of non-Hermiticity and twist angle leads to the emergence of exceptional magic angles, a new form of magic angle for which Dirac-cone flattening occurs precisely at an EP of the velocity operator~\cite{Esparza2025EMAs}. These two examples show three concomitant key elements that can be identified in many other studies of this kind: the emergence of a flat band, the existence of an EP, and a fine tuning of certain control parameters to characterize a manifold for which new phenomena emerge. In bipartite lattices, a sublattice degeneracy mismatch yields flat bands throughout the Brillouin zone also in the NH regime, and at EPs dispersive bands coalesce into exceptional flat bands~\cite{Esparza2026Exceptional}. Here we consider instead the flattening of a Dirac cone: we count the tuning conditions from the symmetries of the node against those of a Hermitian cone with the same symmetries, determine the dispersion that remains, and show how a symmetry that pairs forward and reverse hopping changes both. Symmetry is already known to control the number of tuning conditions and the fractional dispersion at higher-order EPs~\cite{Mandal2021Symmetry,SayyadKunst2022}, and it can also stabilize diabolic Dirac and Weyl points in lattices with gain and loss~\cite{Xue2020NHDirac}, whereas the Dirac points of NH root lattices can turn into higher-order EPs, at which the node itself is defective and the dispersion is sublinear, $|E|\propto q^{1/n}$~\cite{Marques2026Horns}. In contrast, here the Bloch eigenstates at the valley remain independent, while the linear velocity operator can be nonzero and defective even when all its eigenvalues vanish. As a result, the energy splitting vanishes faster than linearly without requiring a flat band throughout the Brillouin zone. 

In the Hermitian case, a prominent result is the development of a criterion to predict the number of tuning parameters needed to flatten a Dirac cone in terms of the symmetry group that protects the Dirac points~\cite{sheffer2023symmetries}. In the NH case, a Dirac cone can flatten even when its velocity operators remain nonzero. By cone flattening we mean that every complex band energy has zero linear slope in every direction away from the node. This condition is local: the bands may still disperse at higher order in momentum and need not be flat throughout the Brillouin zone. In \emph{ordinary flattening}, all velocity operators vanish, so the Hamiltonian has no term linear in momentum. In \emph{exceptional flattening}, the linear term remains nonzero in at least one direction: it mixes orbitals without shifting any band energy to first order. We use the symmetries of the node to count the independent real tuning
conditions required in each case.

\subsection{Key Results}
\label{Sec:Key_results}
\label{Subsec:Key_results}

We establish when a non-Hermitian Dirac cone can flatten
while hopping still mixes orbitals at linear order in momentum. Our
criterion holds for any number of bands meeting at an isolated crossing
with independent eigenstates. Along a direction $\hat{\mathbf{k}}$,
the eigenvalues of the linear Hamiltonian
$V(\hat{\mathbf{k}})=\sum_i\hat{k}_i v_i$ [Eq.~\eqref{Eq:Dirac_node_Hamiltonian}] give the slopes of the
complex band energies. We show that all slopes vanish if and only if
$V(\hat{\mathbf{k}})$ is nilpotent in every direction [Eq.~\eqref{Eq:Nilpotency_criterion}]. For a Hermitian
cone, this requires every velocity matrix $v_i$ to vanish. For a
non-Hermitian cone, $V$ can remain nonzero in at least one direction
even though every band has zero slope [Fig.~\ref{fig:summary}(a)].

For the two-band crossings studied here, flattening the cone requires
at least as many independent tunings as in the Hermitian system with
the same orbitals and symmetries. We show that non-Hermitian hopping
can reduce this number when more than two bands meet. We demonstrate the reduction in two settings: Dirac cones whose velocities are unrestricted combinations of all anticommuting Clifford matrices, and lattice models in which sublattice symmetry allows hopping only between opposite sublattices. The two settings overlap when the velocities omit one Clifford generator, which then acts as the sublattice operator. In the first setting, the two velocity matrices of a two-dimensional cone are unrestricted complex combinations of $2n+1$ anticommuting Clifford matrices, so the square of the linear Hamiltonian is a scalar [Eq.~\eqref{Eq:Clifford_square}]. Flattening requires its three complex coefficients to vanish [Eq.~\eqref{Eq:Clifford_nilpotency_criterion}], which gives six real tuning conditions for any band number $N=2^n$, against $2(2n+1)$ for Hermitian velocities. The counts coincide only for two bands [Fig.~\ref{fig:summary}(b)].

In the second setting, we derive the allowed velocities
from lattice symmetries without imposing a Clifford form. Sublattice symmetry allows hopping only between opposite sublattices, so two successive hops can connect different orbitals on the same sublattice. The product $AB$ of the forward ($A$) and reverse ($B$) hopping blocks describes these amplitudes  [Eq.~\eqref{Eq:CI_square}]. Unlike the scalar in the Clifford family, $AB$ can remain a nonzero matrix even when all its eigenvalues vanish. Hermitian hopping instead gives $AB=AA^\dagger$, whose eigenvalues all vanish only when $A=0$ [Eq.~\eqref{Eq:Hermitian_trace}]. More generally, if a symmetry ties the reverse hopping to the forward hopping through a positive-definite metric $G$, $B=GA^{\mathsf T}G^{-1}$, as Hermiticity does, the two-hop return stays positive and vanishes only when the velocity matrices do. A reduction therefore requires either independent hopping directions or a relation under which return amplitudes can cancel, such as the antisymmetric symplectic matrix $J_s$ of class CI. Such a relation is necessary but not sufficient: the twofold crossing of class AI with $S_+$ in Table~\ref{Tab:Class_Examples} has independent hopping directions and flattens with finite hopping, yet needs as many tunings as its Hermitian counterpart. For $2s$ orbitals per sublattice, with exact sublattice symmetry, the threefold rotation of Sec.~\ref{Sec:Examples}, and mirror and time-reversal symmetries that make the hopping blocks real, we establish that independent forward and reverse hoppings require $2s$ real conditions to flatten all $4s$ bands, compared with $4s^2$ for Hermitian hopping with the same orbitals and symmetries. The class-CI transpose relation  [Eq.~\eqref{Eq:CI_NH_Constraint}] halves both counts, to $s$ and $2s^2$, respectively  [Eqs.~\eqref{Eq:CI_s_constraints} and~\eqref{Eq:Hermitian_trace}]. Thus non-Hermiticity changes the tuning count from quadratic to linear in the number of orbitals, both when forward and reverse hopping are independent and when the class-CI relation ties them [Fig.~\ref{fig:summary}(c)]. In the Hermitian criterion of Ref.~\cite{sheffer2023symmetries}, flattening requires $V=0$, so the tuning count equals the number of symmetry-allowed velocity parameters. Non-Hermitian flattening is limited instead by the two-hop return, which is why its count can grow more slowly with the number of orbitals.

We further show that the class-CI relation changes the dispersion of every band. At a generic collapse with independent hoppings, one orbital state is cut off from the other sublattice at linear order in momentum; under the class-CI relation, one state on each sublattice is cut off. Quadratic hopping reconnects these blocked states and leaves a residual dispersion $|E_j-E_D|\propto r^{z}$, where $E_D$ is the energy of the Dirac point and $r$ the momentum distance from it. We find $z=1+1/(4s)$ for independent hoppings and $z=1+1/(2s)$ under the class-CI relation [Eq.~\eqref{Eq:Residual_dispersion} and Fig.~\ref{fig:summary}(d)]: with two blocked states, the slower quadratic hop weighs more and the cone is flatter.

We demonstrate both the reduction in tuning and the change in dispersion on the same bonds of the eight-band honeycomb lattice in Fig.~\ref{fig:paired_minimal}(a) [Eq.~\eqref{Eq:Paired_honeycomb_blocks}], for which $s=2$. Figure~\ref{fig:paired_minimal}(b) shows how one hopping asymmetry per layer tunes the cone under the class-CI relation [Eq.~\eqref{Eq:Paired_honeycomb_tuning}]. At the open diamond point, the determinant condition alone is satisfied: four bands remain linear, $z=1$, and four have $z=3/2$. At the star point, the trace also vanishes and all eight bands have $z=5/4$. With independent hoppings [Eq.~\eqref{Eq:Independent_honeycomb_blocks}], full flattening instead requires four tunings and gives $z=9/8$. Figure~\ref{fig:paired_minimal}(c) shows this distinction directly: at their respective collapse points, the logarithmic slopes $d\ln|E_j|/d\ln r$ of all eight bands approach $z=5/4$ under the class-CI relation and $z=9/8$ for independent hoppings. An active circuit could test this prediction by varying the directed couplings without changing the lattice geometry.

\subsection{Organization}
\label{Subsec:Organization}

The remainder of this paper is organized as follows. In Sec.~\ref{Sec:Formalism}, we set out the criterion for cone flattening, bound the energy splitting near a flattened cone, and formulate the symmetry constraints on the velocity matrices. Subsequently, Secs.~\ref{Sec:2-fold_degeneracies} and~\ref{Sec:Clifford} treat twofold degeneracies and Clifford representations, respectively. Section~\ref{Sec:Examples} treats multi-orbital nodes of class CI and summarizes its eight-band honeycomb realization (Appendix~\ref{App:Honeycomb}), while Sec.~\ref{Sec:Conclusion} discusses the implications. Finally, the derivations are given in Appendices~\ref{App:Demonstration}--\ref{App:Table_derivations}.

\section{Framework}
\label{Sec:Formalism}

We consider an isolated semisimple $N$-fold degenerate band-touching at $\mathbf{k_D}$
with energy $E_D$. Here semisimple means that the degeneracy has $N$ linearly independent eigenstates, so that the node itself is not an exceptional point. We expand around momentum $\mathbf{K}=\mathbf{k_D}+\mathbf{k}$, for small displacement $\mathbf{k}$. At leading order, the effective Hamiltonian is given by
\begin{equation}
h(\mathbf{k})=E_D I_N+\sum_iv_ik_i+O(|\mathbf{k}|^2),
\label{Eq:Dirac_node_Hamiltonian}
\end{equation}
where we have defined the velocity operators as
\begin{equation}
    v_i=\frac{\partial h(\mathbf{k})}{\partial k_i}\Big|_{\mathbf{k}=0},
\label{Eq:Velocity_operators_definition}
\end{equation}
Here $h(\mathbf{k})$ is the $N\times N$ Hamiltonian of the $N$ bands that meet at the node, whose eigenvalues are the exact band energies near $\mathbf{k_D}$; see Appendix~\ref{App:Demonstration}. Since $h(0)=E_D I_N$, the linear energy slopes are determined entirely by the velocity operators, which need not be Hermitian.

For a Hermitian cone, all linear energy slopes vanish only if every $v_i=0$. For a NH cone the corresponding condition is that the linear Hamiltonian $V(\mathbf{k})=\sum_i v_i k_i$ be nilpotent in every momentum direction~\cite{Mathes1991Linear}:
\begin{equation}
    [V(\mathbf{k})]^N=0\quad\forall\mathbf{k}\in\mathbb{R}^d.
\label{Eq:Nilpotency_criterion}
\end{equation}
As shown in Appendix~\ref{App:Demonstration}, Eq.~\eqref{Eq:Nilpotency_criterion} is necessary and sufficient for cone flattening. If $V(\mathbf{k})$ is nonzero in at least one direction, the flattening is exceptional: in that direction the linear Hamiltonian is defective, while the $N$ states at the node remain independent. If every $v_i$ vanishes, the flattening is ordinary.

Equation~\eqref{Eq:Nilpotency_criterion} constrains the part of the Hamiltonian linear in momentum. Tuning the Dirac velocity to zero does not in general cancel the quadratic hopping. This hopping can still split the bands. To bound this splitting, write $\mathbf{k}=r\hat{\mathbf{k}}$ and let $\nu$ be the smallest positive integer for which $V(\hat{\mathbf{k}})^\nu=0$ in every direction. As shown in Appendix~\ref{App:Demonstration}, 
\begin{equation}
 |E_j(\mathbf{k})-E_D|=O\!\left(r^{1+1/\nu}\right)
 \quad\text{for every band }j .
\label{Eq:Residual_dispersion}
\end{equation}
Equation~\eqref{Eq:Residual_dispersion} is an upper bound on the energy splitting. At a generic collapse of a Dirac point with sublattice symmetry in the hopping families considered below, every band reaches this power if quadratic hopping connects the missing input and output orbital combinations in each hopping direction that lacks a linear channel. If the corresponding matrix element vanishes along a momentum direction, the bands can be flatter along that direction (Appendix~\ref{App:Hopping_dispersion}).

\subsection{Statement of the criterion}

To fix the number of parameters needed to reach the cone flattening condition in Eq.~\eqref{Eq:Nilpotency_criterion}, we first construct the most general velocity matrices allowed by the symmetry group of the system. Formally, given an $N$-fold degeneracy, we express the velocity operators as a linear combination
\begin{equation}
    v_i=\sum_{\alpha=0}^{N^2-1} v_{i,\alpha}M_\alpha,
\end{equation}
where $\{M_\alpha\}$ is the basis for the $N\times N$ dimensional matrices, which we can choose Hermitian as long as $v_{i,\alpha}\in\mathbb C$. Then, given the symmetry group $G$ that acts through a representation $D(G)$ in this space, we define $\mathcal{V}_G$ as the subspace characterized by the parameters constrained by the action
\begin{equation}
    g\,v_i g^{-1}=\sum_{j}D(g)_{ij}v_j,
\end{equation}
for every $g\in G$. Finally, we define the subset $\mathcal{Z}_G\subset\mathcal{V}_G$ for which Eq.~\eqref{Eq:Nilpotency_criterion} holds, so the codimension
\begin{equation}
    \delta_G=\textrm{dim}_\mathbb{R}\mathcal{V}_G-\dim_\mathbb{R}\mathcal{Z}_G
\label{Eq:Codimension_definition}
\end{equation}
counts the independent real conditions on the symmetry-allowed velocities. If ordinary and exceptional collapse occur on different branches, the count applies to each branch separately. Throughout, the matched Hermitian problem uses the same orbitals and the same representation of every imposed symmetry, with the additional requirement $H=H^\dagger$. We compare velocities at an established node; any tuning needed to produce the node is counted separately. We also recover the result of Ref.~\cite{sheffer2023symmetries} in the Hermitian limit, since in such case $\mathcal{Z}_G=\{0\}$ and thus $\delta_G$ is defined as the dimensionality of the symmetry-allowed real vector space $\mathcal{V}_G$. Within the same non-Hermitian space, exceptional collapse always needs fewer conditions than ordinary collapse: a nonzero nilpotent branch $\mathcal{Z}_G$ lowers the count from $\dim_{\mathbb R}\mathcal{V}_G$ to $\delta_G$. This alone does not imply fewer tunings than in the Hermitian problem. Hermiticity removes velocity parameters, so the matched Hermitian space, and with it the Hermitian count, can be smaller from the outset. The two counts must therefore be compared directly. For instance, for class AI with $S_+$ in Table~\ref{Tab:Class_Examples}, exceptional collapse needs $\delta_{\rm E}=4$ conditions against $\delta_0=8$ for ordinary collapse, yet the Hermitian count is also $\delta_{\rm H}=4$.

To translate this count into experimentally adjustable parameters, we express the velocity coefficients in terms of microscopic hopping amplitudes, non-reciprocity strength, or dissipative couplings. The symmetry count gives the number of knobs to tune when the microscopic controls vary the collapse conditions independently near the solution. Relations among the hoppings can enforce some conditions automatically; in other realizations the available controls may never reach collapse.

Finally, we emphasize that this counting assumes that the underlying band degeneracy is maintained while the parameters are varied. Its symmetry protection must therefore be established first. If the symmetry of the system allows for mass-like terms that lift the degeneracy, the conditions needed to eliminate them must be counted in addition to those for the velocity collapse.

\subsection{Non-spatial symmetries}

The 38-fold symmetry classes of NH systems are described in terms of different symmetries that relate the Hamiltonian with its own complex conjugate, transpose and adjoint~\cite{Kawabata2019Symmetry}. Given a non-spatial symmetry that acts locally in the vicinity of the Dirac node as
\begin{equation}
    U_g h^{\sharp}(\mathbf{k})U_g^{-1}=s_g h(R_g\mathbf {k}),
\end{equation}
where $\sharp=T,*,\dagger$, $s_g=\pm1$ and $R_g$ is the concomitant transformation acting over the momentum coordinates, then direct differentiation according to Eq.~\eqref{Eq:Velocity_operators_definition} gives
\begin{equation}
    U_g v_i^{\sharp}U_g^{-1}=s_g\sum_j(R_g)_{ji}v_j,
\label{Eq:Nonspatial_symmetries}
\end{equation}
so the velocities retain the information regarding the transformation of the momentum space. For instance, ordinary time reversal has $R_g=-I_d$, while a fixed-momentum $\mathcal{PT}$ constraint has $R_g=I_d$. However, if there is more than one Dirac node, and a symmetry operation exchanges them, this equation relates their projected matrices rather than constraining one node independently. This is usually the case in lattice systems, as dictated by the fermion-doubling theorem. For a transpose or adjoint symmetry, its action on the effective Hamiltonian $h(\mathbf{k})$ must be derived explicitly before Eq.~\eqref{Eq:Nonspatial_symmetries} can be applied.

\subsection{Crystal symmetries}

If the crystalline symmetry of the parent tight-binding Hamiltonian leaves the Dirac node invariant, it can impose restrictions over the coefficients. For instance, for a unitary crystalline operation preserving the node in $\mathcal{C}_n$, the consistent
velocity transformation in the corresponding vector space is
\begin{equation}
    D(\mathcal{C}_n)v_iD(\mathcal {C}_n)^{-1}=\sum_j(R_{2\pi/n})_{ji}v_j.
\label{Eq:Crystal_symmetries}
\end{equation}
The specific form of the representation $D(\mathcal C_n)$ is fixed by the orbital content of the Bloch basis. Notably, these constraints can tie velocity components together. However, in general they do not remove the mixed nilpotency condition in Eq.~\eqref{Eq:Nilpotency_criterion}, so even if the different components are tied by symmetry, the nilpotency of each one of them is not enough to establish cone flattening.

\begin{table*}[t]
\small
\setlength{\tabcolsep}{11pt}
\renewcommand{\arraystretch}{1.12}
\begin{tabular}{|lcccccc|}
\hline
Symmetry class & Node conditions & $\textrm{dim}_{\mathbb R}\mathcal{V}_G$ & $\textrm{dim}_{\mathbb R}\mathcal{Z}_G$ & $\delta_{\rm E}$ & $\delta_0$ & $(n_{\rm H},\delta_{\rm H})$\\
\hline
AI with $S_+$ & $4$ & $8$ & $4$ & $4$ & $8$  & $(2,4)$\\
AI with $S_+$, $C_3$ & $0$ & $4$ & $2$ & $2$ & $4$ & $(0,2)$\\
AI with $S_+$, $C_3$, $M_x$ & $0$ & $2$ & $1$ & $1$ & $2$  & $(0,1)$ \\
\hline
BDI$^\dagger$ & $3$ & $8$ & $3$ & $5$ & $8$ & $(2,4)$\\
BDI$^\dagger$, $C_3$ & $1$ & $2$  & $0$ & --- & $2$ & $(0,2)$\\
BDI$^\dagger$, $C_3$, $M_x$ & $1$ & $1$ & $0$ & --- & $1$ & $(0,1)$\\
\hline
\end{tabular}
\caption{Resolved real coefficient codimension counts for the representative example of a fixed honeycomb valley pair. The conditions for the other valley can be determined by symmetry. The node conditions account for the constraints needed to impose the existence of a semisimple degeneracy at the node, when it is not enforced by the symmetries alone. The $\delta$ columns count conditions on velocities after imposing Eq.~\eqref{Eq:Nilpotency_criterion} to that node, where $\delta_E$ refers to a generic nonzero nilpotent branch, and $\delta_0$ to the zero tuple, a trivial solution to Eq.~\eqref{Eq:Nilpotency_criterion} which is always present. A dash means that no exceptional branch exists. In BDI$^\dagger$, a common imaginary nodal energy is usually allowed, unless the additional spatial $\mathcal{PT}$ is imposed. The last column gives the same counts for the matched Hermitian problem, with the same orbitals and symmetry representations and $H=H^\dagger$: $n_{\rm H}$ is the number of node conditions, and $\delta_{\rm H}$ is the number of velocity conditions for collapse. Hermitian collapse is always ordinary, so $\delta_{\rm H}$ equals the dimension of the Hermitian velocity space. Non-Hermiticity lowers the tuning count only if $\delta_{\rm E}<\delta_{\rm H}$, which occurs in no row.}
\label{Tab:Class_Examples}
\end{table*}

\section{Twofold degeneracies}
\label{Sec:2-fold_degeneracies}

To illustrate how the scheme works, here we develop the formalism for the simplest case of a single band touching between two bands, $N=2$ in two dimensions, $d=2$. The most general expression for the velocity operators in this setting is
\begin{equation}
    v_i=\sum_{\alpha=0}^3v_{i,\alpha}\sigma_\alpha,\quad i=x,y,
\label{Eq:Velocity_twofold_degeneracy}
\end{equation}
where $\sigma_0=I_2$ and $\sigma_{1,2,3}$ are the usual representation of the Pauli matrices, and the coefficients $v_{i,\alpha}\in\mathbb{C}$. Then if we define the vector $\mathbf{v_i}=(v_{i,1},v_{i,2},v_{i,3})$, we can write the nilpotency condition in Eq.~\eqref{Eq:Nilpotency_criterion} as
\begin{equation}
    v_{i,0}=0,\quad\mathbf{v^\mathsf{T}_i}\mathbf{v_j}=0\quad\forall i,j.
\label{Eq:Twofold_criterion}
\end{equation}
Here, the vector product does not include complex conjugation, which allows for non-trivial solutions. Every non-vanishing solution of this set of equations will describe an exceptional collapse, as a consequence of the defectiveness of the full linear term in Eq.~\eqref{Eq:Nilpotency_criterion}. For instance, without symmetry the two velocities have 16 real parameters. At collapse, their traceless vectors must lie on a common complex null line in $\mathbb C^3$. This line contributes one complex parameter, and the two amplitudes contribute two more. The nonzero locus thus has real dimension six, giving exceptional codimension 10, whereas ordinary collapse has codimension 16.

Following this prescription, we include specific values of the codimension $\delta_G$ for some representative examples in terms of their symmetry class, as well as the exceptional nature of the cone flattening in each case, in Table~\ref{Tab:Class_Examples}. The full calculations for each example can be found in Appendix~\ref{App:Table_derivations}. Comparing with the matched Hermitian counts in the last column, we find that no twofold entry of Table~\ref{Tab:Class_Examples} lowers the number of real tuning conditions: an exceptional branch, when present, requires at least as many conditions as the Hermitian collapse. The multiband families in Secs.~\ref{Sec:Clifford} and~\ref{Sec:Examples} do exhibit a reduction.

\section{Clifford representation}\label{Sec:Clifford}

The twofold degeneracy case shows a property that can be generalized for $N$-fold degeneracies, as long as the system allows for an underlying Clifford representation of the Hamiltonian. For $N=2^n$, we restrict the velocity matrices to the following Clifford form and allow all its coefficients to vary independently over the complex numbers:
\begin{equation}
    v_i=\sum_{\alpha=1}^{2n+1} v_{i,\alpha} \Gamma_\alpha,
\end{equation}
where the gamma matrices satisfy the Clifford algebra $\{\Gamma_\alpha,\Gamma_\beta\}=2\delta_{\alpha\beta}$. Then, by virtue of this anti-commutation relation, we can express
\begin{equation}
    V(\mathbf{k})^2=\sum_{i,j}k_ik_j\left[\sum_{\alpha=1}^{2n+1}v_{i,\alpha}v_{j,\alpha}\right] I_N.
\label{Eq:Clifford_square}
\end{equation}
Thus, as the only way for a nilpotent operator to be proportional to the identity is to be zero, we end up with
\begin{equation}
    \mathbf{v_i}^\mathsf{T}\mathbf{v_j}=0\quad\forall i,j,
\label{Eq:Clifford_nilpotency_criterion}
\end{equation}
where we have defined the vectors $\mathbf{v_i}=(v_{i,\alpha})_{\alpha=1}^{2n+1}$ and, again, the linear product does not involve complex conjugation. This is a generalization of Eq.~\eqref{Eq:Twofold_criterion} for $N=2^n$-fold degeneracies, and as in that case, not all of these equations impose independent constraints over the parameter space. 

To be more precise, we collect the conditions of Eq.~\eqref{Eq:Clifford_nilpotency_criterion} in the symmetric $d\times d$ matrix
\begin{equation}
    f_{ij}=\mathbf{v_i}^\mathsf{T}\mathbf{v_j}.
\end{equation}
Since $f_{ij}=f_{ji}$, this gives $d(d+1)/2$ equations. They need not be independent, because some of the vectors $\mathbf{v_i}\in\mathbb{C}^{2n+1}$ may be proportional to each other. To count the independent conditions near a solution, we vary the velocity coefficients slightly and ask how many of the functions $f_{ij}$ change independently. This number is the rank of the Jacobian, the matrix of first derivatives of the $f_{ij}$ with respect to the complex velocity coefficients, which has $d(d+1)/2$ rows. If $k$ of the velocity vectors are linearly independent, this complex rank is
\begin{equation}
    \frac{d(d+1)}{2}-\frac{(d-k)(d-k+1)}{2}=dk-\frac{k(k-1)}{2}.
\end{equation}
All $d(d+1)/2$ conditions are therefore independent only when $k=d$, that is, when the velocity vectors of the $d$ momentum directions are linearly independent; for $k<d$ some conditions are not independent at linear order. Each complex condition counts as two real ones, so the Jacobian with respect to the real and imaginary parts of the coefficients has twice this rank. The vectors satisfying Eq.~\eqref{Eq:Clifford_nilpotency_criterion} span a subspace of $\mathbb{C}^{2n+1}$ on which the bilinear form vanishes, whose dimension is at most $\lfloor (2n+1)/2 \rfloor=n$ (Appendix~\ref{App:Clifford}), so $k\leq n$. Thus $N\geq 2^d$ is necessary for all conditions to be independent at a collapsed cone in this Clifford representation, although collapse itself is possible below this threshold.

Even when all conditions are independent at linear order, their number need not fix the codimension of the solution set. The linearized count gives the local codimension where the equations are regular; at singular points, higher-order dependencies can make it underestimate the codimension. For this reason, Appendix~\ref{App:Clifford} gives the full count for unrestricted complex coefficients in this Clifford representation, whereas an actual orbital representation imposes additional symmetry constraints. In particular, for $d=2$ and $N=2^n\geq4$, exceptional collapse in this representation costs six real conditions independently of $N$, whereas the matched Hermitian count $2(2n+1)$ grows with $N$ [Fig.~\ref{fig:summary}(b)]. For $N=2$, in contrast, both counts equal six, so that, as for the twofold entries of Table~\ref{Tab:Class_Examples}, no reduction occurs.

\section{Multi-orbital nodes of class CI}
\label{Sec:Examples}

To illustrate how the principle works beyond twofold degeneracies, we consider now a two-dimensional valley pair with $2s$ internal degrees of freedom such as spin or orbital content, with $s\geq1$. We take a sublattice symmetry of the form $S=\sigma_3\otimes I_{2s}$ and the multi-band representation of $C_3=\textrm{diag}[I_{2s},e^{i2\pi/3}I_{2s}]$. From here on, $\sigma_i$ are the Pauli matrices acting on the sublattice subspace. Notably, the presence of sublattice symmetry in this form forbids the presence of intra-sublattice processes, and $C_3$ enforces the hopping amplitudes to be momentum-dependent, therefore fixing $H(\mathbf{k}=0)=0_{4s}$, up to a common reference energy that we set to zero. So far, we can express the node Hamiltonian as
\begin{equation}
    h_+(\mathbf{k})=
    \begin{pmatrix}
        0 & Ak_- \\ Bk_+ & 0
    \end{pmatrix}\equiv V(\mathbf{k}),
\label{Eq:CI_velocity_form}
\end{equation}
for $A$ and $B$ arbitrary complex matrices and $k_\pm=k_x\pm ik_y$.

Furthermore, ordinary spinless time reversal combined with the mirror $M_x$ gives the conjugating constraint in Eq.~\eqref{Eq:Mirror_conjugation}, which makes $A$ and $B$ real without relating them. In contrast, the transpose relation in Eq.~\eqref{Eq:C2T_Symmetry} would enforce $B=A^{\mathsf T}$. Here we instead impose transpose particle-hole symmetry:
\begin{equation}
\begin{split}
    U_CH^\mathsf{T}(-\mathbf{k})U_C^{-1}& =-H(\mathbf{k}), \\
    U_C=\sigma_z\otimes J_s\quad, &\quad U_CU_C^*=-I_{4s},
\end{split}
\end{equation}
Combining this operation with $S$ and $H(-\mathbf p)=H(\mathbf p)^*$ for Bloch momentum $\mathbf p$ gives $\mathcal J H^\dagger\mathcal J^{-1}=H$, with $\mathcal J=\operatorname{diag}(J_s,J_s)$. Thus the two directed Bloch blocks obey $Y=J_sX^\dagger J_s^{-1}$, and at linear order
\begin{equation}
    B=J_sA^\mathsf{T}J_s^{-1},
\label{Eq:CI_NH_Constraint}
\end{equation}
where $J_s$ is the $2s$-dimensional symplectic matrix that we represent as
\begin{equation}
    J_s=
    \begin{pmatrix}
    0 & I_s \\ -I_s & 0    
    \end{pmatrix}.
\label{Eq:Symplectic_matrix}
\end{equation}

We can exploit the chiral structure of the velocity operator, as its square can be written as
\begin{equation}
    V^2(\mathbf{k})=\mathbf{k}^2\begin{pmatrix}
        AB & 0 \\ 0 & BA
    \end{pmatrix},
\label{Eq:CI_square}
\end{equation}
and therefore any even power of it will retain its block-diagonal structure, with powers of $AB$ and $BA$, so we can focus on the spectrum of any of them in order to count the parameter space for band collapse. Notably, we can rearrange the eigenvalue problem of $AB$ as
\begin{equation}
\begin{split}
    \det(\lambda I_{2s}-AB)&=\det(\lambda I_{2s}-A J_sA^\mathsf{T}J_s^{-1})
    \\ &=\frac{\det(\lambda J_s-AJ_sA^\mathsf{T})}{\det J_s}.
\end{split}
\end{equation}
As $J_s$ is an antisymmetric matrix, $A J_sA^\mathsf{T}$ is also antisymmetric. Therefore, we can express this determinant as the square of a Pfaffian,
\begin{equation}
    \det(\lambda I_{2s}-AB)=\frac{\big(\textrm{pf}(\lambda J_s-AJ_sA^\mathsf{T})\big)^2}{(\textrm{pf} J_s)^2}\equiv p^2_A(\lambda),
\end{equation}
where $p_A(\lambda)$ is a polynomial of degree $s$ with leading term $\lambda^s$. Moreover, as both $J_s$ and $A$ are real-valued matrices, all the coefficients of $p_A(\lambda)$ are real quantities. Consequently, at $r=|\mathbf{k}|>0$ the characteristic polynomial of the velocity operator reads
\begin{equation}
\begin{split}
    \det(EI_{4s}-V(\mathbf{k}))&=\det(E^2I_{2s}-r^2AB)\\
 &=r^{4s}p_A(E^2/r^2)^2 .
\end{split}
\label{Eq:CI_s_constraints}
\end{equation}
Collapse therefore requires every coefficient below the leading term of $p_A$ to vanish. Appendix~\ref{App:s_velocity} shows that at least $s$ independent real tuning conditions are needed in the full set of allowed hoppings. When only these $s$ conditions are imposed, each directed hopping block generically has rank $2s-1$: it transmits $2s-1$ independent orbital combinations at linear order and misses one. The factors $k_\pm$ in Eq.~\eqref{Eq:CI_velocity_form} change only their phases as the momentum direction varies, so this count is the same in every direction. At collapse the transpose symmetry also gives $V^{2s}=0$ (Appendix~\ref{App:s_velocity}).

To emphasize the difference with the trivial collapse, we now consider the Hermitian case, in which
\begin{equation}
    B=A^\mathsf{T}=J_sA^\mathsf{T}J_s^{-1}\quad\Longrightarrow\quad [A,J_s]=0.
\end{equation}
Thus, the structure of $A$ is constrained to
\begin{equation}
    A=
    \begin{pmatrix}
       X & Y \\ -Y & X 
\end{pmatrix},
\end{equation}
where $X$ and $Y$ are real $s\times s$ matrices, so it has a total of $2s^2$ independent real entries. Thereby, as $A$ is a real matrix, $AB=AA^\mathsf{T}$ is positive semidefinite and thus its spectrum can completely vanish if and only if
\begin{equation}
    \textrm{tr}[AA^\mathsf{T}]=\sum_{i,j}A_{ij}^2=0,
\label{Eq:Hermitian_trace}
\end{equation}
so every entry has to be equal to zero, which requires the fine tuning of a total of $2s^2$ real parameters. Remarkably, as $s$ increases, the codimension of the trivial collapse grows quadratically, compared with the linear growth of the exceptional branch. Moreover, the case $s=1$ admits cone flattening of exceptional nature by adjusting just one parameter, in comparison to the two needed in the Hermitian case. Namely, for $s=1$, $AJ_1A^{\mathsf T}=(\det A)J_1$, so $AB=(\det A)I_2$ and collapse requires only $\det A=0$, whereas the Hermitian condition $[A,J_1]=0$ restricts $A$ to $aI_2+bJ_1$ with $\det A=a^2+b^2$, which vanishes only for $a=b=0$.

\begin{figure*}[t]
    \centering
    \includegraphics[width=.92\textwidth]{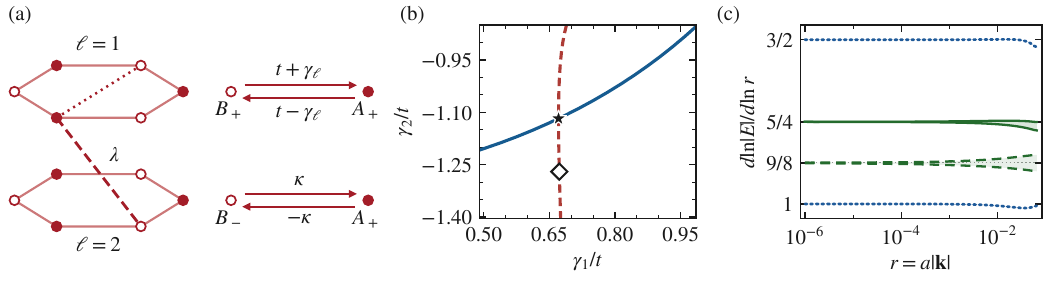}
    \caption{Dirac cone flattening with class-CI and independent hoppings on the same eight-band honeycomb lattice.
    (a) One hexagon per layer. Filled and open sites denote the two sublattices; solid, dotted, and dashed bonds indicate nearest-neighbor, third-neighbor, and interlayer hopping, respectively. The arrows show the directed hopping amplitudes of Eq.~\eqref{Eq:Paired_honeycomb_blocks}.
    (b) Zero contours of $\chi_1$ (solid) and $\chi_2$ (dashed) from Eq.~\eqref{Eq:Paired_honeycomb_tuning} class-CI model. At the open diamond only $\chi_2$ vanishes; at the star both vanish.
    (c) Range of logarithmic slopes $d\ln|E_j|/d\ln r$ for all eight bands along $\arg k_+=\pi/12$, with $r=a|\mathbf{k}|$ and $a$ the nearest-neighbor distance. The solid boundaries show the class-CI hoppings at the star in (b) [Eq.~\eqref{Eq:Paired_honeycomb_blocks}]; the dashed boundaries show the independent hoppings at their own collapse point [Eq.~\eqref{Eq:Independent_honeycomb_blocks}]. The slopes approach $5/4$ and $9/8$, respectively. At the open diamond in (b) (dotted), four slopes approach $1$ and four approach $3/2$.}
\label{fig:paired_minimal}
\end{figure*}

For comparison, we now hold the band number and the spatial and sublattice symmetries fixed, and remove the transpose relation, which leaves two independent real hopping blocks. At $4s$ bands, the non-Hermitian and matched Hermitian counts are then $2s$ and $4s^2$, respectively, rather than $s$ and $2s^2$ [Fig.~\ref{fig:summary}(c)]. The class-CI relation halves both tuning counts. It also changes the dispersion: with independent hoppings one direction generically transmits all $2s$ orbital combinations at linear order, whereas under the class-CI relation neither direction does. For generic quadratic hopping the residual power increases from $1+1/(4s)$ to $1+1/(2s)$ (Appendix~\ref{App:Hopping_dispersion}).

The same argument determines when non-Hermiticity can lower the count. If a symmetry ties the reverse block to the forward one through a real symmetric positive-definite metric $G$, $B=GA^{\mathsf T}G^{-1}$, then $AB$ is similar to $MM^{\mathsf T}$ with $M=G^{-1/2}AG^{1/2}$. This product is positive semidefinite, so it is nilpotent only if $A=0$, and no exceptional branch exists. The transpose time reversal of Eq.~\eqref{Eq:C2T_Symmetry}, $B=A^{\mathsf T}$, is of this kind; the Hermitian relation $B=A^\dagger$ is its complex analog. Conversely, for otherwise unconstrained blocks, an exceptional branch exists whenever the metric is not definite. Such a metric has a nonzero null vector $v$, with $v^{\mathsf T}Gv=0$ for $B=GA^{\mathsf T}G^{-1}$, or $v^\dagger Gv=0$ for $B=GA^\dagger G^{-1}$. The rank-one hopping $A=uv^{\mathsf T}$, or $A=uv^\dagger$, with any $u\neq0$, then gives $AGA^{\mathsf T}=(v^{\mathsf T}Gv)\,uu^{\mathsf T}=0$, or $AGA^\dagger=(v^\dagger Gv)\,uu^\dagger=0$, so $AB=0$ although $A\neq0$: the linear Hamiltonian is nonzero with $V^2=0$. Every antisymmetric metric, such as $J_s$, has null vectors, and so do indefinite symmetric and pseudo-Hermitian metrics. Whether the metric is definite therefore decides whether exceptional flattening is possible at all. How much it lowers the count depends on the symmetry: the twofold entries of Table~\ref{Tab:Class_Examples} have exceptional branches but no reduction. A reduction therefore requires a relation that does not make the two-hop return positive, so that contributions from different hopping paths can cancel. This holds when the two directions are independent ($2s$ conditions) and when they are related through the antisymmetric symplectic matrix $J_s$ of class CI ($s$ conditions), for which such contributions enter with opposite signs.

The Clifford representation of Sec.~\ref{Sec:Clifford} is the scalar case of this rule. There $V^2=[\mathbf{c}(\mathbf{k})\cdot\mathbf{c}(\mathbf{k})]\,I_N$ with $c_\alpha(\mathbf{k})=\sum_i k_iv_{i,\alpha}$, so the two-hop return is a complex quadratic form rather than a matrix. Hermiticity makes $\mathbf{c}$ real and $\mathbf{c}\cdot\mathbf{c}=|\mathbf{c}|^2$ definite, which forces $V=0$, whereas for complex $\mathbf{c}$ the form has nonzero null vectors. If the velocities do not involve one of the generators, that generator anticommutes with them and acts as a sublattice operator, and in its eigenbasis the two-hop return of the off-diagonal blocks is $(\mathbf{c}\cdot\mathbf{c})\,I$. Nilpotency then forces this return to vanish, $V^2=0$ and $\nu=2$. The class-CI node with $s=1$ is a lattice example of this scalar case. There $J_1A^{\mathsf T}J_1^{-1}=\textrm{adj}\,A$, so $AB=(\det A)\,I_2$ and $V^2=r^2(\det A)\,I_4$. For real $A$, $\det A$ is an indefinite quadratic form of the four entries, so a single real condition, $\det A=0$, flattens the cone, compared with two for Hermitian hopping and six for unrestricted complex Clifford velocities with $N=4$. The scalar structure is the same; the counts differ because the symmetries allow different velocity parameters. With generic blocks, $AB$ can be nilpotent without vanishing, which allows longer hop sequences, $\nu=2s$ or $4s$, and tuning counts that grow with $s$.

\subsection{Eight-band honeycomb realization}

Figure~\ref{fig:paired_minimal}(a) shows the honeycomb bilayer used to compare hoppings tied by the class-CI relation with independent ones on the same bonds. Each sublattice carries two layer modes in each of two partner sectors, giving eight bands in all. On layer $\ell$, the nearest-neighbor amplitudes in opposite directions are $t+\gamma_\ell$ and $t-\gamma_\ell$; the two layer asymmetries $\gamma_1$ and $\gamma_2$ can be varied independently. Class-CI transpose symmetry ties the reverse hoppings to the forward ones. Releasing that relation allows the partner sector to have its own layer asymmetries without changing the lattice geometry. A reciprocal third-neighbor hopping supplies a quadratic term that remains finite when the linear energy slopes vanish. Appendix~\ref{App:Honeycomb} gives the class-CI and independent Bloch Hamiltonians in Eqs.~\eqref{Eq:Paired_honeycomb_blocks} and~\eqref{Eq:Independent_honeycomb_blocks}, respectively, and describes how directed circuit couplings could implement them.

Figure~\ref{fig:paired_minimal}(b) shows where the two conditions for flattening the cone under the class-CI relation are met in the $(\gamma_1,\gamma_2)$ plane. The dashed contour marks zero determinant and the solid contour zero trace for the matrix describing two successive linear hops, to the opposite sublattice and back [Eq.~\eqref{Eq:Paired_honeycomb_tuning}]. At the open diamond point only the determinant vanishes: four bands remain linear, $z=1$, and four have $z=3/2$ in $|E_j-E_D|\propto r^{z}$, where $r$ is the momentum distance from the valley (Appendix~\ref{App:Honeycomb}). At the star point the contours cross, and all eight bands have $z=5/4$. With independent hoppings, reaching full collapse requires four tunings and gives $z=9/8$. Figure~\ref{fig:paired_minimal}(c) distinguishes these cases directly. Along the same momentum direction, the logarithmic slopes $d\ln|E_j|/d\ln r$ approach the exponent $z$: at the respective collapse points, all eight bands approach $z=5/4$ under the class-CI relation and $z=9/8$ for independent hoppings, whereas at the open diamond four bands approach $z=1$ and four approach $z=3/2$.

\section{Discussion and outlook}
\label{Sec:Conclusion}

We have shown that a non-Hermitian Dirac cone flattens when its linear Hamiltonian is nilpotent, and that symmetry decides whether this can happen with fewer tunings than in the Hermitian cone: the reverse hopping must be independent of the forward hopping or related to it in a way that lets two-hop return amplitudes cancel. In particular, in the multiband representation of Sec.~\ref{Sec:Examples}, the exceptional count grows linearly with the band number, whereas the matched Hermitian count grows quadratically. Nevertheless, an exceptional branch alone does not guarantee this reduction, as the twofold entries of Table~\ref{Tab:Class_Examples} show. Moreover, the comparison assumes exact sublattice symmetry and concerns local collapse, rather than exact flatness throughout the Brillouin zone.

Two bulk signatures follow at the exceptional collapse point [star in Fig.~\ref{fig:paired_minimal}(b)]. First, in one valley the number of Bloch states per unit area within $|E-E_D|<\epsilon$ scales as $\epsilon^{8/5}$: the disk in complex energy samples a momentum area of order $(\epsilon^{4/5})^2$. Note that this counts complex Bloch energies, rather than spectral weight in a real-frequency interval. Second, for a simple pole the squared norm of the residue of $(\omega I-H)^{-1}$, summed over calibrated orbital channels, is the Petermann factor $K_j=\|\tilde\psi_j\|^2\|\psi_j\|^2/|\langle\tilde\psi_j|\psi_j\rangle|^2$~\cite{Wiersig2023}. Here $\langle\tilde\psi_j|$ and $|\psi_j\rangle$ are the left and right eigenstates at the same simple pole. For the eight-band model at the star, we evaluate $K_j$ from the overlap of the normalized left and right eigenstates along $\arg k_+=\pi/12$, the direction shown in Fig.~\ref{fig:paired_minimal}(c). On all eight bands, $r^{3/2}K_j$ approaches $1.36$ as the valley is approached, consistent with $K_j\propto r^{-3/2}$ on this ray. In contrast, on mirror rays only the residue of the full degenerate pair is unambiguous. Experimentally, periodic connections or a single cell programmed at fixed momentum would isolate these Bloch signatures from open-boundary skin accumulation. Driving each orbital in turn gives the response matrix, from which the complex band energies can be recovered even when the peaks overlap (Appendix~\ref{App:Honeycomb}).

Beyond the clean limit, once the linear energy slopes vanish, disorder and interactions compete with a smaller kinetic energy scale. Simple power counting then suggests that potential disorder and long-range Coulomb interactions, both marginal at a two-dimensional linear Dirac point, become relevant at the collapsed cone. In particular, disorder can give inequivalent orbitals different lifetimes~\cite{Papaj2019NodalArc}. Comparing random intersublattice hoppings with random onsite energies would therefore reveal over what momentum range the clean $r^{5/4}$ and $r^{9/8}$ laws remain visible above the disorder broadening. Similarly, electromagnetic fluctuations can renormalize the velocity of dispersive NH Dirac fermions~\cite{MurshedRoy2024Electrodynamics}. In the present setting, the question is whether interactions shift only the hopping amplitudes needed for collapse or also change the residual dispersion once those amplitudes are retuned.

A further question is when the loss of Dirac velocity extends to the entire band. In the chiral continuum model of twisted bilayer graphene, the vanishing of the Dirac velocity at a magic angle accompanies exact flatness throughout the moir\'e Brillouin zone~\cite{Tarnopolsky2019Origin,sheffer2023symmetries}. In our honeycomb lattice, by contrast, a symmetry-allowed quadratic hopping restores dispersion near the valley. NH graphene bilayers with exceptional magic angles~\cite{Esparza2025EMAs} offer a concrete test: vary a symmetry-allowed tunneling amplitude, retune to cancel the linear energy slopes, and follow both the real and imaginary parts of the band energy across the zone. Their residual momentum dependence would distinguish a locally flattened cone from a flat complex band.

\section*{Acknowledgment} 
This work is supported by Fondecyt (Chile) Grant  No.   1230933 (V.J.). J.P.E. acknowledges support from Agencia Nacional de Investigación y Desarrollo (ANID) – Scholarship Program through the Doctorado Nacional Grant No. 2024-21240412.


\appendix

\section{Proof of the criterion}
\label{App:Demonstration}

Here we prove that the criterion of Eq.~\eqref{Eq:Nilpotency_criterion} detects cone flattening and distinguishes ordinary from exceptional flattening. The statement is the following theorem.

\emph{Theorem.} Let $H(\mathbf{k})$ be a twice continuously differentiable complex matrix near $\mathbf{k}=0$. Assume $E_D$ is an isolated and semisimple eigenvalue of $H(\mathbf{k}=0)$ with algebraic and geometric multiplicity $N$, so there is no defectiveness at the node. 

Let $h(\mathbf{k})$ be the $N\times N$ Hamiltonian of this cluster, namely the action of $H(\mathbf{k})$ on the $N$-dimensional spectral subspace of the bands near $E_D$, written in a basis that varies smoothly with $\mathbf{k}$. Its eigenvalues are then the exact cluster energies, it is twice continuously differentiable, and $h(0)=E_DI_N$. Define the velocity operators and their linear combination as

\begin{equation}
    v_i=\frac{\partial h(\mathbf{k})}{\partial k_i}\Big|_{\mathbf{k}=0},\quad V(\mathbf{k})=\sum_i v_ik_i.
\end{equation}
Finally, denote the eigenvalues in the cluster around $E_D$ as $E_n(\mathbf{k})$, with $n=1,2,\dots,N$. Then, the following conditions are all equivalent to each other:
\begin{enumerate}
    \item All first-order slopes of the complex band energies vanish,
\begin{equation}
    \max_n|E_n(\mathbf{k})-E_D|=o(|\mathbf{k}|).
\label{Eq:App1_Cond1}
\end{equation}

    \item The characteristic polynomial of every linear combination of velocities collapses identically,
\begin{equation}
    \det(zI_N-V(\mathbf{k}))=z^N,\quad\forall\mathbf{k}\in\mathbb{R}^d,\forall z\in\mathbb{C}.
\label{Eq:App1_Cond2}
\end{equation}

    \item Every linear combination of velocities is nilpotent,
\begin{equation}
    [V(\mathbf{k})]^N=0,\quad\forall\mathbf{k}\in\mathbb{R}^d.
\label{Eq:App1_Cond3}
\end{equation}
\end{enumerate}

The zero tuple $v_i=0$ gives ordinary collapse. Nonzero $V(\mathbf{k})$ satisfying the same conditions is defective wherever it is nonzero and gives exceptional linear collapse. Neither statement requires an exactly flat band.

\emph{Proof.} The strategy to prove the equivalence between these three statements is to prove that all of them necessarily imply each other. To this end, we will show $1\Rightarrow2\Rightarrow3\Rightarrow1$, in terms of which all of the other two conditions can be obtained starting from any of them individually.

\underline{$1\Rightarrow2$:}\\
Since $h(\mathbf{k})$ is twice continuously differentiable with $h(0)=E_DI_N$, its Taylor expansion reads
\begin{equation}
 h(\mathbf{k})=E_D I_N+V(\mathbf{k})+O(|\mathbf{k}|^2).
\end{equation}
Write $\mathbf{k}=k\hat{k}$, where $\hat{k}$ is a unit vector and $k=|\mathbf{k}|$. Then,
\begin{equation}
    V(\hat{k})+O(k)=\frac{h(\mathbf{k})-E_D I_N}{k}.
\end{equation}
Notice that the eigenvalues of the operator on the right side of this equation are precisely $\lambda_n(k)=\frac{E_n(\mathbf{k})-E_D}{k}$. Then, by virtue of Eq.~\eqref{Eq:App1_Cond1}, we know that $\lim_{k\to0^+}\lambda_n(k)=0\,\forall n$. Therefore the eigenvalues of $V(\hat{k})$ are all zero, or equivalently
\begin{align}
    \det(z I_N-V(\hat{k}))=z^N\quad\forall z\in\mathbb{C}.
\end{align}
Finally, by homogeneity we can reconstruct the full linear combination for arbitrary momentum as
\begin{align}
    \det(z I_N-V(\mathbf{k}))&=\det(zI_N-k V(\hat{k})) \\
    &=k^N\det\big((z/k)I_N-V(\hat{k})\big) \\
    &=k^N (z/k)^N=z^N\quad\forall z\in\mathbb{C},
\end{align}
which is precisely condition 2 [Eq.~\eqref{Eq:App1_Cond2}].

\underline{$2\Rightarrow3$:}\\
The equivalence is provided by the Cayley-Hamilton theorem which establishes that if $p_M(z)$ defines the characteristic polynomial of the matrix $M$, then $p_M(M)=0$. In our case, Eq.~\eqref{Eq:App1_Cond2} constitutes the characteristic polynomial of $V(\mathbf{k})$ as
\begin{equation}
    p_V(z)=\det(zI_N-V(\mathbf{k}))=z^N.
\end{equation}
Then, by direct application of the theorem,
\begin{equation}
    p_V(V)=[V(\mathbf{k})]^N=0\quad\forall\mathbf{k}\in\mathbb{R}^d,
\end{equation}
which is exactly condition 3 [Eq.~\eqref{Eq:App1_Cond3}].

\underline{$3\Rightarrow 1$:}

As the linear combination $V(\mathbf{k})$ is nilpotent, define $\nu$ as the nilpotency index, which means
\begin{equation}
    \nu=\min\{n\geq1: V(\hat{k})^n=0\text{ for every }\hat{k}\},
\end{equation}
so $1\leq\nu\leq N$. Then, consider again the operator
\begin{equation}
    A(\mathbf{k})=\frac{h(\mathbf{k})-E_D I_N}{k}\equiv V(\hat{k})+\Delta(k),
\end{equation}
where we know that $\Delta(k)=O(k)$ and $V(\hat{k})=O(k^0)$. Using an induced operator norm, the following bounds hold uniformly in $\hat{k}$:
\begin{equation}
    ||V(\hat{k})||\leq V,\quad ||\Delta(\mathbf{k})||\leq D k,
\end{equation}
The norm is submultiplicative and bounds the spectral radius. Thus $\|A(\mathbf{k})\|$ is bounded by a constant $C$ for small $k$.

Now, using the telescopic identity, we can express
\begin{equation}
    [A(\mathbf{k})]^\nu-[V(\hat{k})]^\nu=\sum_{j=0}^{\nu-1}[A(\mathbf{k})]^{\nu-1-j}\Delta(\mathbf{k})[V(\hat{k})]^j.
\end{equation}
By homogeneity, if $[V(\mathbf{k})]^\nu=0$, then $[V(\hat{k})]^\nu=0$. The key advantage of this expression is the fact that every term is linear in $\Delta(\mathbf{k})$, and therefore we can bound them as a whole by
\begin{equation}
    ||[A(\mathbf{k})]^\nu||\leq Dk \sum_{j=0}^{\nu-1} C^{\nu-1-j} V^j\equiv C_1k,
\end{equation}
for some constant $C_1$. Finally, we can express this bound in terms of the eigenvalues of $A(\mathbf{k})$ as
\begin{equation}
    \max_n\frac{|E_n(\mathbf{k})-E_D|^\nu}{k^\nu}\leq C_1 k,
\end{equation}
which after a direct algebra leads to
\begin{equation}
    \max_n|E_n(\mathbf{k})-E_D|\leq C_1^{1/\nu} k^\frac{1+\nu}{\nu}=O(k^{1+\frac{1}{\nu}}),
\end{equation}
and as $\nu\geq1$, this implies Eq.~\eqref{Eq:App1_Cond1} and concludes the proof. This bound applies to each band. Appendix~\ref{App:Hopping_dispersion} shows when the hopping amplitudes force every band to reach this power.

\section{Residual dispersion from the hopping amplitudes}
\label{App:Hopping_dispersion}

At a collapsed Dirac point with sublattice symmetry and $2s$ orbitals on each sublattice, the residual dispersion is set by which orbital combinations the linear hopping misses and how the quadratic hopping restores them. Write $\mathbf k=r\hat{\mathbf k}$  and measure energy from $E_D$. Along a fixed direction, the two off-diagonal blocks of $h-E_DI_{4s}$ expand as
\begin{equation}
 X=rA+r^2C+O(r^3),\qquad Y=rB+r^2D+O(r^3),
\label{Eq:App_block_expansion}
\end{equation}
where $A$ and $B$ are the forward and reverse linear hoppings along $\hat{\mathbf k}$, and $C$ and $D$ are the quadratic ones.

Each linear hopping process moves the modes to the other sublattice with an amplitude proportional to $r$. If a hopping block misses one orbital combination, $Au=0$, it also leaves one combination unreached, $w^\dagger A=0$. A sequence of linear hops then starts at $w$, which no linear hop reaches, and ends at $u$, which has no linear hop out. At a collapsed cone the states therefore form sequences that end after $\nu$ hops, with $V^\nu=0$. With independent hoppings only one direction misses a combination, and a single sequence runs through all $4s$ states, $\nu=4s$. Under the class-CI relation both directions miss one, and the states split into two sequences of $2s$, $\nu=2s$. The quadratic hopping, with amplitude $r^2w^\dagger Cu$, carries the end of a sequence back to its start and closes a loop of $\nu$ states. The energy of this loop follows from its $\nu-1$ linear hops and one quadratic hop, $|E_j-E_D|^{\nu}\propto r^{\nu-1}r^2$, so that $|E_j-E_D|\propto r^{1+1/\nu}$: $r^{1+1/(4s)}$ for independent hoppings and $r^{1+1/(2s)}$ under the class-CI relation. Shorter sequences give the slow quadratic hop more weight, which is why the class-CI relation flattens the cone further.

\emph{Proof.} Two bounds make this picture exact. Here $f\asymp g$ means that $f/g$ stays between two positive constants as $r\to0$, so that $f$ and $g$ scale with the same power of $r$. First, since $h-E_DI_{4s}$ has only off-diagonal blocks,
\begin{equation}
 \prod_{j=1}^{4s}|E_j-E_D|=|\det X|\,|\det Y|.
\label{Eq:App_energy_product}
\end{equation}
A block of full rank gives $|\det X|\asymp r^{2s}$. A block that misses one combination gives $|\det X|\asymp r^{2s+1}$ if $w^\dagger Cu\neq0$, because the leading term of $\det X$ then contains $2s-1$ linear amplitudes and one quadratic amplitude. The product therefore scales as $r^{4s+1}$ for independent hoppings and as $r^{4s+2}$ under the class-CI relation, that is, as $r^{4s(1+1/\nu)}$ in both cases. Second, $V^\nu=0$ gives $|E_j-E_D|\leq C_0r^{1+1/\nu}$ for each band (see Appendix~\ref{App:Demonstration} and Ref.~\cite{Moro1997Lidskii} for the general framework of perturbation theory). Dividing the product by the upper bounds for the other $4s-1$ bands gives a lower bound of the same order, so every band disperses as $|E_j-E_D|\asymp r^{1+1/\nu}$, with prefactors that may differ between bands and momentum directions. On a direction where $w^\dagger Cu=0$, the upper bound still holds but does not fix the leading dispersion.

Consider now the particular eight-band example ($s=2$) of Sec.~\ref{Sec:Examples}. At the star in Fig.~\ref{fig:paired_minimal}(b), $A$ is proportional to the real symmetric matrix $A_e$ of rank three (Appendix~\ref{App:Honeycomb}), so $u=w$, and the quadratic term $t_3(f^*)^2I_4$ couples them directly. Hence $|\det X|\asymp r^5$, the transpose relation gives $|\det Y|=|\det X|$, and the product scales as $r^{10}$; with $V^4=0$, every band disperses as $r^{5/4}$, as shown in Fig.~\ref{fig:paired_minimal}(c). The prefactor is nearly the same in every direction: numerically, at $r=10^{-5}$, $|E_j|/(tr^{5/4})$ lies between $1.049$ and $1.051$ for all eight bands over 61 equally spaced directions. The independent model of Eq.~\eqref{Eq:Independent_honeycomb_blocks} has one invertible block and one of rank three, so the product scales as $r^9$ and, with $V^8=0$, every band disperses as $r^{9/8}$. The $\kappa=0$ sector is the independent case with $s=1$, with product $r^5$ and dispersion $r^{5/4}$ (Table~\ref{Tab:Honeycomb_points}).

\section{Counting of constraints for the Clifford representation}\label{App:Clifford}

To prove that $k\leq n$, define $U$ as the vector space spanned by the vectors satisfying
\begin{equation}
    \mathbf{v_i}^\mathsf{T}\mathbf{v_j}=0\quad\forall i,j.
\label{Eq:Isotropic_subspace}
\end{equation}
As only $k$ of these vectors are linearly independent, and $U=\textrm{span}[\mathbf{v_i}]$, then $\dim U=k$.

Then, define the space $U^\perp$ as all the vectors that are simultaneously orthogonal to every vector in $U$ in terms of the bilinear product, without complex conjugation. For this product on $\mathbb{C}^l$, we have
\begin{equation}
    \dim U+\dim U^\perp =l. 
\end{equation}
However, by virtue of Eq.~\eqref{Eq:Isotropic_subspace}, $U \subseteq U^\perp$, which implies $\dim U^\perp\geq k$. Finally, putting it all together we get
\begin{equation}
    k\leq l-k\quad\Longrightarrow\quad k\leq\lfloor l/2\rfloor.
\end{equation}
Finally, replacing the value of the corresponding degeneracy to $l=2n+1$ gives the result applied in Sec.~\ref{Sec:Clifford} of the main text.

We now count the free coefficients at rank $k$, setting $D=2n+1$. The $j$th basis vector of $U$ obeys $j-1$ orthogonality conditions and one independent null condition, since the nondegenerate quotient has dimension $D-2(j-1)\ge3$. Changing basis in $U$ removes $k^2$ redundant complex parameters, whereas specifying the $d$ velocity vectors in $U$ adds $dk$. Hence the complex dimension is $F(k)=k(D+d)-(3k^2+k)/2$. Since $F(k)$ increases up to $k_*=\min(d,n)$, collapse costs $2[dD-F(k_*)]$ real conditions. In contrast, for the same Hermitian generators the coefficients are real and must all vanish, giving $dD$ conditions.

\section{Global count of the velocity conditions}\label{App:s_velocity}

Under the class-CI relation, flattening the cone requires the two-hop return
\begin{equation}
    K(A)=AB=AJ_sA^\mathsf{T}J_s^{-1}
\label{Eq:App_K(A)}
\end{equation}
to be nilpotent, so that all its eigenvalues vanish. The class-CI relation makes these eigenvalues come in pairs. Since $\lambda J_s-AJ_sA^\mathsf{T}$ is antisymmetric, its determinant is the square of its Pfaffian, and
\begin{equation}
    \det(\lambda I_{2s}-K(A))=\frac{[\textrm{pf}(\lambda J_s-AJ_sA^\mathsf{T})]^2}{(\textrm{pf} J_s)^2}\equiv[p_A(\lambda)]^2,
\label{Eq:App_p_A(lambda)}
\end{equation}
with
\begin{equation}
    p_A(\lambda)=\lambda^s+\sum_{j=1}^{s}\chi_j(A)\lambda^{s-j}.
\end{equation}
The eigenvalues of $K$ are thus the $s$ roots of $p_A(\lambda)$, each appearing twice. They all vanish when $p_A(\lambda)=\lambda^s$, that is, when
\begin{equation}
    \chi_j(A)=0,\quad j=1,\dots,s.
\label{Eq:App_Polynomial_coefficients}
\end{equation}
Since $A$ and $J_s$ are real, the $\chi_j$ are real, so flattening is described by $s$ real equations, as stated in Eq.~\eqref{Eq:CI_s_constraints}. The number of equations alone does not fix the number of tunings, because over the reals a single equation can impose more than one condition, as $x^2+y^2=0$ does. Equation~\eqref{Eq:App_s_Jacobian} below shows that these $s$ equations are independent.

\begin{table*}[t]
\renewcommand{\arraystretch}{1.25}
\begin{tabular}{|l|c|c|c|c|c|c|}
\hline
Case & Hamiltonian & Collapse conditions & Tuned asymmetries$/t$ & Jacobian & Ranks of $V^n$ & $z$ (bands)\\
\hline
Class CI, star & Eq.~\eqref{Eq:Paired_honeycomb_blocks} & $\chi_1=\chi_2=0$, Eq.~\eqref{Eq:Paired_honeycomb_tuning} & $(\gamma_1,\gamma_2)=(3,-5)/\sqrt{20}$ & $16/5$ & $6,4,2,0$ & $5/4$ (8)\\
\hline
\begin{tabular}[c]{@{}l@{}}Class CI,\\ open diamond\end{tabular} & Eq.~\eqref{Eq:Paired_honeycomb_blocks} & $\chi_2=0$ only, Eq.~\eqref{Eq:Paired_honeycomb_tuning} & $(\gamma_1,\gamma_2)\simeq(0.673,-1.27)$ & --- & $6,4,4,4$ & $1$ (4), $3/2$ (4)\\
\hline
\begin{tabular}[c]{@{}l@{}}Class CI, entry $(1,3)$\\ of $A_1$ raised by $0.05t$\end{tabular} & Eq.~\eqref{Eq:Paired_honeycomb_blocks} & \begin{tabular}[c]{@{}c@{}}$\chi_1=-\tfrac12\operatorname{tr}K_e=0$,\\ $\chi_2=\det A_e=0$\end{tabular} & $(\gamma_1,\gamma_2)\simeq(0.668,-1.115)$ & $3.14$ & $6,4,2,0$ & $5/4$ (8)\\
\hline
\begin{tabular}[c]{@{}l@{}}$\kappa=0$ sector,\\ independent \\ blocks ($s=1$)\end{tabular} & Eq.~\eqref{Eq:Paired_honeycomb_blocks} & $\chi_1=\chi_2=0$, Eq.~\eqref{Eq:Paired_honeycomb_tuning} & $(\gamma_1,\gamma_2)\simeq(0.672,-1.153)$ & $3.59$ & $3,2,1,0$ & $5/4$ (4)\\
\hline
Independent hoppings & Eq.~\eqref{Eq:Independent_honeycomb_blocks} & \begin{tabular}[c]{@{}c@{}}four coefficients of\\ $\det(\lambda-K)$ vanish\end{tabular} & \begin{tabular}[c]{@{}c@{}}$(\gamma_1,\gamma_2,\gamma'_1,\gamma'_2)\simeq$\\ $(0.763,-1.285,0.969,-0.685)$\end{tabular} & $-0.90$ & $7,6,\ldots,1,0$ & $9/8$ (8)\\
\hline
\end{tabular}
\caption{Collapse points of the eight-band honeycomb model of Eqs.~\eqref{Eq:Paired_honeycomb_blocks} and~\eqref{Eq:Independent_honeycomb_blocks}, for $(t,\lambda,t_3)=(1,0.5,0.1)$, $\kappa=0.2$ except in the $\kappa=0$ row, and $\kappa'=0.1$ in the independent model. The tuned asymmetries make the collapse conditions vanish. The Jacobian is the determinant of the matrix of derivatives $\partial\chi_i/\partial\gamma_j$ of the collapse conditions in the third column with respect to the tuned asymmetries, in the order listed; for the independent model, the conditions are the coefficients of $\lambda^3,\lambda^2,\lambda,1$ in $\det(\lambda-K)$ and the asymmetries are $(\gamma_1,\gamma_2,\gamma'_1,\gamma'_2)$. As for the Jacobian of Eq.~\eqref{Eq:App_s_Jacobian}, a nonzero value means that each asymmetry tunes the conditions independently. At the open diamond only one condition is imposed, so no determinant is given. The ranks are those of $V$, $V^2$, $V^3,\ldots$, where $V=V(\hat{\mathbf{k}})$ is the linear Hamiltonian of Eqs.~\eqref{Eq:Dirac_node_Hamiltonian} and~\eqref{Eq:Nilpotency_criterion} at the valley along $\arg k_+=\pi/12$, an $8\times8$ matrix ($4\times4$ in the $\kappa=0$ row). The first power with zero rank is the nilpotency index $\nu$ of Eq.~\eqref{Eq:Residual_dispersion}. The drop in rank from one power to the next counts the hop sequences of Appendix~\ref{App:Hopping_dispersion} that are still running: two sequences of four states at the star and after retuning, one sequence of four states in the $\kappa=0$ sector, and one sequence of eight states with independent hoppings. At the open diamond the ranks stop decreasing at four, the number of bands with a nonzero linear slope, so $V$ is not nilpotent. The last column gives the exponent of $|E_j-E_D|\propto r^z$, with $z=1+1/\nu$ from Eq.~\eqref{Eq:Residual_dispersion} and Appendix~\ref{App:Hopping_dispersion}, and the number of bands in parentheses; at the open diamond, $z=3/2$ holds on the four bands on which $V^2=0$ (Appendix~\ref{App:Honeycomb})}.
\label{Tab:Honeycomb_points}
\end{table*}

These $s$ conditions can be tuned independently. To show this, we construct hoppings with $s$ control parameters $\mathbf{c}=(c_1,\ldots,c_s)$, each of which sets exactly one $\chi_j$. Consider a chain of $s$ orbitals in which hopping moves the amplitude one step along the chain, while the last orbital feeds back to all of them with amplitudes $-c_s,\ldots,-c_1$:
\begin{equation}
    C(\mathbf{c})=
    \begin{pmatrix}
        0 & 1 & 0 & \cdots & 0 \\
        0 & 0 & 1 & \cdots & 0 \\
        \vdots & & &  & \vdots \\
        0 & \cdots & \cdots & 0 & 1\\
        -c_s & -c_{s-1} & \cdots & -c_2 & -c_1
    \end{pmatrix},
\end{equation}
with $C(c_1)=-c_1$ for $s=1$. The feedback amplitudes fix the eigenvalues of this chain,
\begin{equation}
    \det(\lambda I_s-C(\mathbf{c}))=\lambda^s+\sum_{j=1}^s c_j \lambda^{s-j}.
\end{equation}
We let the forward hopping act as the identity on the first $s$ orbitals and as this chain on the remaining $s$:
\begin{equation}
\begin{split}
    &A(\mathbf{c})=\textrm{diag}(I_s,C^\mathsf{T}(\mathbf{c})), \\
    &B(\mathbf{c})=J_sA^\mathsf{T}(\mathbf{c})J_s^{-1}=\textrm{diag}(C(\mathbf{c}),I_s),
\end{split}
\end{equation}
which obey the class-CI relation. The two-hop return is then $K=\textrm{diag}(C(\mathbf{c}),C^\mathsf{T}(\mathbf{c}))$, so $p_A(\lambda)=\det(\lambda I_s-C(\mathbf{c}))$ and
\begin{equation}
    \chi_j(A(\mathbf{c}))=c_j\quad\Longrightarrow\quad \frac{\partial\chi_i}{\partial c_j}=\delta_{ij}.
\label{Eq:App_s_Jacobian}
\end{equation}
Each control parameter tunes exactly one condition, so the $s$ conditions are independent and $s$ tunings suffice.

At $\mathbf{c}=0$ the feedback vanishes, and the chain only moves the amplitude forward until it vanishes after $s$ steps. The forward hopping then misses a single orbital combination, and the two-hop returns form a single pair of sequences of length $s$.

It remains to show that no other choice of hoppings flattens the cone with fewer than $s$ conditions. To do so, we sort all flattened cones by how their two-hop returns die away and count the conditions for each kind.

A flattened cone requires $K^n=0$ for some $n$: repeated two-hop returns carry every amplitude to zero after a finite number of steps. The orbital states then form hop sequences, each ending on a state that the next return sends to zero. Under the class-CI relation the sequences come in identical pairs: in an orbital basis compatible with this relation, $K=\textrm{diag}(W,W^\mathsf{T})$~\cite{Fassbender1999}, where $W$ moves the amplitude along $b$ sequences of lengths $n_1,\dots,n_b$, with $\sum_in_i=s$, and $W^\mathsf{T}$ runs through the partner sequences.

A sequence can end only where one of the two hops of a return is blocked. Let $a=2s-\textrm{rank}\,A$ be the number of orbital combinations that the forward hopping misses; by the class-CI relation the reverse hopping misses equally many. Every combination missed by the reverse hop ends a sequence, so $a\leq2b$. Conversely, the $2b$ sequence ends cannot outnumber the $2a$ combinations missed in the two directions, so $b\leq a$. Each flattened cone is therefore labeled by its type $(n_1,\dots,n_b;a)$, with $b\leq a\leq2b$. The point $\mathbf{c}=0$ above is of type $(s;1)$: a single pair of sequences of length $s$, with one missed combination.

\emph{Counting.} For a given type, the number of conditions $\Delta_{\rm p}$ is the number of real hopping parameters, $4s^2$, minus the number that remain free. We count the free parameters in two steps.

(i) \emph{Returns.} The returns allowed by the class-CI relation are $K=\Omega J_s^{-1}$ with $\Omega=AJ_sA^\mathsf{T}$ antisymmetric, which gives $s(2s-1)$ parameters. Those with sequence lengths $n_1,\dots,n_b$ form a family of $2s^2-2Q$ parameters, where $Q=\sum_{i,j}\min(n_i,n_j)$. This is half the dimension, $4s^2-4Q$, of the set of all $2s\times2s$ matrices with the same Jordan structure as $K$, as for nilpotent orbits on symmetric spaces in general~\cite{Kostant1971Orbits}. For a single pair, $Q=s$, so this family has $s$ parameters fewer than all allowed returns; these are the $s$ conditions $\chi_j=0$.

(ii) \emph{Hoppings with the same return.} A change of orbital basis on one sublattice that respects the class-CI relation, $SJ_sS^\mathsf{T}=J_s$, maps $A\to AS$ and $B\to S^{-1}B$ and leaves $K=AB$ unchanged. Such changes have $s(2s+1)$ parameters, of which $a(a+1)/2$ only add missed combinations to the orbitals and so leave $A$ unchanged. In addition, the $a$ combinations missed by the reverse hop can be placed anywhere among the $2b$ sequence ends, which gives $a(2b-a)$ parameters. Each return thus arises from a family of $s(2s+1)-a(a+1)/2+a(2b-a)$ hoppings.

Subtracting (i) and (ii) from $4s^2$ gives
\begin{equation}
 \Delta_{\rm p}=2Q-s-2ab+\frac{3a^2+a}{2}.
 \label{Eq:App_paired_global_count}
\end{equation}

Two features make a single pair of sequences with one missed combination the cheapest type. First, blocking more combinations than the sequences require costs conditions: at fixed $b$, $\Delta_{\rm p}$ increases with $a$ throughout $b\leq a\leq2b$. Second, splitting the returns into more pairs costs conditions: every ordered pair of distinct sequences adds at least one to $Q$, so $Q\geq s+b(b-1)$. Together,
$\Delta_{\rm p}\geq2Q-s-\tfrac12b(b-1)\geq s+\tfrac32b(b-1)\geq s$, with equality only for $a=b=1$. For the honeycomb model, $s=2$, the five types $(2;1)$, $(2;2)$, $(1,1;2)$, $(1,1;3)$, and $(1,1;4)$ cost $2$, $5$, $5$, $9$, and $16$ conditions; the last is $A=0$, the ordinary collapse. At the minimum, each hopping block has rank $2s-1$, $V$ annihilates one orbital combination on each sublattice, and $V^{2s}=0$ is the first vanishing power.

Now, without the class-CI relation, we set $m=2s$. Lowering the rank of $A$ to $\rho$ costs $(m-\rho)^2$ conditions. The return $AB$ then acts only on the $\rho$ combinations that $A$ transmits, through a $\rho\times\rho$ block of the reverse hopping, and making this block nilpotent costs $\rho$ further conditions. The total $(m-\rho)^2+\rho$ is smallest, equal to $2s$, at $\rho=m$ or $m-1$: one direction transmits all combinations and the other misses one. A single sequence then runs through all $4s$ states, and $V^{4s}=0$.

We numerically validate both steps of the count independently for every type with $s\leq3$. We obtain (i) as the number of independent ways to deform $\textrm{diag}(W,W^\mathsf{T})$ by basis changes with $SJ_sS^\mathsf{T}=J_s$, and (ii) as the dimension of the set of hoppings with $AJ_sA^\mathsf{T}=\Omega$ and $\textrm{rank}\,A=2s-a$. Both calculations agree with the expressions above for all types. Separately, we also project random hoppings onto the collapse set and measure the local codimension there without using Eq.~\eqref{Eq:App_paired_global_count}, which gives $s$ under the class-CI relation and $2s$ for independent hoppings, together with the ranks of the velocity powers and the dispersion exponents. Appendix~\ref{App:Hopping_dispersion} combines these ranks with the quadratic hopping to obtain the dispersion of both families.

\section{Details of the eight-band honeycomb model}
\label{App:Honeycomb}

This appendix describes the lattice model behind Fig.~\ref{fig:paired_minimal} and Table~\ref{Tab:Honeycomb_points}. It tests the general results of Sec.~\ref{Sec:Examples} and Appendices~\ref{App:Hopping_dispersion} and~\ref{App:s_velocity} on a concrete realization with $s=2$. Appendix~\ref{App:Honeycomb_model} constructs the model with class-CI hoppings and shows that two layer asymmetries flatten the cone exceptionally. Appendix~\ref{App:Honeycomb_independent} considers the forward and reverse hoppings that vary independently on the same bonds, which raises the count to four tunings and changes the dispersion from $r^{5/4}$ to $r^{9/8}$. Appendix~\ref{App:Honeycomb_circuit} shows how an active circuit can implement the model and read out its complex band energies.

\subsection{Model and collapse}
\label{App:Honeycomb_model}

The two layer asymmetries flatten the cone with two conditions, and the flattening is exceptional. The model has two layer modes in each of two transpose-partner sectors on each sublattice [$s=2$, Fig.~\ref{fig:paired_minimal}(a)]. For Bloch momentum $\mathbf p$, let $f(\mathbf p)=\sum_{j=1}^3e^{i\mathbf p\cdot\boldsymbol\delta_j}$, with $\boldsymbol\delta_1=(0,1)$ and $\boldsymbol\delta_{2,3}=(\pm\sqrt3/2,-1/2)$ in units of the nearest-neighbor distance, and let $f_3(\mathbf p)=f(-2\mathbf p)$ be the third-neighbor form factor. The forward and backward hopping blocks read
\begin{equation}
\begin{gathered}
 X=f A_1+t_3 f_3 I_4,\quad
 Y=J_2 X^\dagger J_2^{-1},\\
 A_1=\begin{pmatrix}T_+&\kappa I_2\\\kappa I_2&T_-\end{pmatrix},\\
 T_\pm=t I_2+\lambda\sigma_x\pm\operatorname{diag}(\gamma_1,\gamma_2).
\end{gathered}
\label{Eq:Paired_honeycomb_blocks}
\end{equation}
Here $\gamma_\ell$ sets the nonreciprocity on layer $\ell$, $\lambda$ couples the layers across sublattices, and $\kappa$ mixes the partner sectors. The reciprocal third-neighbor hopping $t_3$ preserves all these symmetries.

The identity $f_3=(f^*)^2-2f$ gives $X=fA_e+t_3(f^*)^2 I_4$ with $A_e=A_1-2t_3 I_4$. Since $f$ vanishes linearly at the valley, only $A_e$ enters the velocity, while $t_3(f^*)^2I_4$ supplies the quadratic hopping. The two-hop return splits into two identical blocks, $A_eJ_2A_e^{\mathsf T}J_2^{-1}=\operatorname{diag}(P,P^{\mathsf T})$, with $P=(T_+-2t_3I_2)(T_--2t_3I_2)-\kappa^2I_2$. Collapse therefore requires $P$ to be nilpotent, which gives the two conditions
\begin{equation}
 \chi_1=-\operatorname{tr}P=0,\qquad \chi_2=\det P=0.
\label{Eq:Paired_honeycomb_tuning}
\end{equation}
The matched Hermitian problem instead requires all $2s^2=8$ symmetry-allowed velocity parameters to vanish.

At the star in Fig.~\ref{fig:paired_minimal}(b), both conditions hold and the two asymmetries tune them independently (Table~\ref{Tab:Honeycomb_points}). There $P\neq0$ but $P^2=0$: two successive linear hops still transfer amplitude between orbitals, but four give zero. Each hopping block misses one orbital combination, $V^4=0$, and every band disperses as $r^{5/4}$ (Appendix~\ref{App:Hopping_dispersion}). At the open diamond only $\chi_2=0$, so $P$ has a single zero eigenvalue. Four bands keep a nonzero linear slope, while $V^2$ vanishes on the other four, which are therefore at most of order $r^{3/2}$ (Appendix~\ref{App:Demonstration}). Since both blocks still have rank three, the product of all eight energies scales as $r^{10}$ (Appendix~\ref{App:Hopping_dispersion}); the four linear bands account for $r^4$, so each of the other four scales as $r^{3/2}$.

\subsection{Independent hoppings}
\label{App:Honeycomb_independent}

Without the class-CI relation, the same bonds require four conditions and leave an $r^{9/8}$ dispersion. The second sector then has its own asymmetries, $T'_\pm=tI_2+\lambda\sigma_x\pm\operatorname{diag}(\gamma'_1,\gamma'_2)$, and the two directions of the partner-changing link carry independent amplitudes $\kappa$ and $\kappa'$:
\begin{equation}
\begin{gathered}
 X=f\begin{pmatrix}T_+&\kappa I_2\\\kappa I_2&T'_-\end{pmatrix}+t_3f_3I_4,\\
 Y=f^*\begin{pmatrix}T_-&\kappa' I_2\\\kappa' I_2&T'_+\end{pmatrix}+t_3f_3^*I_4.
\end{gathered}
\label{Eq:Independent_honeycomb_blocks}
\end{equation}
Equation~\eqref{Eq:Paired_honeycomb_blocks} is recovered for $\gamma'_\ell=\gamma_\ell$ and $\kappa'=-\kappa$. In general, collapse requires all four nontrivial coefficients of the characteristic polynomial of the $4\times4$ two-hop return to vanish, which the four asymmetries achieve independently (Table~\ref{Tab:Honeycomb_points}). The forward block is then invertible and the backward one misses a single combination, so the amplitude survives a single sequence of eight hops, $V^8=0$, and all eight bands disperse as $r^{9/8}$.

Setting $\kappa=0$ in Eq.~\eqref{Eq:Paired_honeycomb_blocks} gives the four-band version of this comparison. The two sectors then decouple, and within one sector the blocks $T_\pm-2t_3I_2$ act as independent forward and reverse hoppings with $s=1$. Two conditions, against four in the matched Hermitian family, flatten the cone, and all four bands disperse as $r^{5/4}$ (Table~\ref{Tab:Honeycomb_points}).

\subsection{Circuit implementation and readout}
\label{App:Honeycomb_circuit}

An active circuit can implement Eq.~\eqref{Eq:Paired_honeycomb_blocks} with four voltage channels per sublattice and signed nonreciprocal couplings~\cite{Hofmann2019circuit,Helbig2020}. At the collapse the layer-2 hoppings are $t+\gamma_2\simeq-0.118t$ and $t-\gamma_2\simeq2.118t$, so one direction inverts the signal. The reciprocal $\lambda$ links connect opposite sublattices in different layers, and the partner-changing links carry $+\kappa$ in $X$ and $-\kappa$ in $Y$. Sharing the settings on symmetry-related bonds and compensating unequal diagonal admittances with grounding elements enforces the assumed symmetry, independently of tuning the two asymmetries.

The Bloch spectrum at collapse is complex, with $\max|\mathrm{Im}\,E|\simeq1.3t$ over the Brillouin zone. A uniform loss above this rate stabilizes the full lattice but far exceeds the pole magnitudes near the node, about $0.0033t$ at $r=0.01$, so it blurs them into a single peak. A single cell programmed at fixed momentum avoids this: there a loss $\Gamma=0.004t$ already exceeds the largest growth rate, $0.0028t$. Driving each orbital in turn gives the response matrix $G(\omega)=[(\omega+i\Gamma)I-H(\mathbf k)]^{-1}$, and the eigenvalues of $(\omega+i\Gamma)I-G^{-1}(\omega)$ recover the Bloch energies without resolving separate peaks. At the valley, the traceless part of this reconstructed Hamiltonian measures departures from the ideal degeneracy $E_DI_8$, and its diagonal gives the onsite shifts to trim before scanning momentum. The same reconstruction gives $\chi_1$ and $\chi_2$ at fixed small $r$. The intersublattice block of the reconstructed Hamiltonian is $X=fA_e+t_3(f^*)^2I_4$, so $X/f$ differs from $A_e$ by a term of order $r$. Subtracting the reciprocal quadratic term $t_3(f^*)^2I_4$ before dividing by $f$ removes this bias, and extrapolating $X/f$ to $r\to0$ does the same when $t_3$ is not known. The two asymmetries can then be trimmed in situ against the measured collapse conditions rather than relying on component tolerances. This readout is ideal; in practice its precision also depends on channel calibration and noise.

\section{Derivation of the twofold entries in Table~\ref{Tab:Class_Examples}}
\label{App:Table_derivations}

We now apply the criterion in Eq.~\eqref{Eq:Nilpotency_criterion} to two specific entries of the symmetry classification in Ref.~\cite{Kawabata2019Symmetry} for $d=2$. To do so, we work on a representation with two translation-separated valleys located at $\mathbf{K_\pm}$. We assume no valley-mixing terms, but a symmetry-allowed transformation that connects them. For instance, in the context of the honeycomb lattice, they may be connected by time-reversal symmetry. Therefore, it is enough to consider the codimension of an individual valley and then a symmetry that exchanges valleys sets the flattening conditions of the opposite one.

As our criterion is established for semisimple nodes, we first construct the most general symmetry-allowed Hamiltonian linear in momentum and apply the conditions needed for a twofold degeneracy. Namely, for $\mathbf{K=K_\pm+k}$ we set $h_\pm(\mathbf{k}=0)=E_D I_2$, so there is no defectiveness coming from the original band-touching. Only after that we apply the nilpotency criterion in the form of Eq.~\eqref{Eq:Twofold_criterion} for each symmetry class, and compute the codimension accordingly.

\subsection{Class AI with sublattice symmetry}

Consider the effects of spinless time-reversal symmetry represented by $\mathcal{T}=K$ combined with sublattice symmetry $S=\sigma_3$, acting over the two-dimensional degenerate space surrounding $\mathbf{K}_+$. Notably, $\mathcal{T}^2=S^2=I_2$ and $[\mathcal{T},S]=0$. Taking into account the valley degree of freedom, their representatives are $\mathcal{T}=\tau_x\otimes\sigma_0 K$ and $S=\tau_0\otimes\sigma_3$. In the 38-fold classification, this is AI with $S_+$. In this case, time-reversal exchanges the valleys through
\begin{equation}
    h_+(\mathbf{k})=h^*_-(-\mathbf{k}).
\end{equation}
Hence, it is enough to consider the collapse of one of them to account for the codimension calculation.

In this case, the most general operator allowed by these symmetries is
\begin{equation}
    h_+(\mathbf{k})=
    \begin{pmatrix}
        0 & u+\boldsymbol{\alpha}\cdot\mathbf{k} \\ v+\boldsymbol{\beta}\cdot\mathbf{k} & 0
    \end{pmatrix},
\end{equation}
where $u,v\in\mathbb{C}$ and $\boldsymbol{\alpha},\boldsymbol{\beta}\in\mathbb{C}^2$ are independent variables. Hence, $E_D=0$ and to impose the ordinary degeneracy we must restrict $u=v=0$. Notice that the weaker condition $uv=0$ gives rise to an exceptional degeneracy already at zero-momentum, and therefore is discarded. Now, as $\boldsymbol{\alpha}$ and $\boldsymbol{\beta}$ are unrestricted, the vector space of the velocity coefficients is spanned by complex tuples of $\sigma_1$ and $\sigma_2$, so $\dim_\mathbb{R}\mathcal{V}_G=8$.

Then, the linear term is such that
\begin{equation}
    V(\mathbf{k})^2=(\boldsymbol{\alpha}\cdot\mathbf{k})(\boldsymbol{\beta}\cdot\mathbf{k})I_2.
\end{equation}
Therefore, imposing it to vanish for all real $\mathbf{k}$ we get that either $\boldsymbol{\alpha}=0$ or $\boldsymbol{\beta}=0$. On either nonzero branch the linear Hamiltonian is nilpotent and the cone flattening is exceptional. Each branch has real dimension $\dim_\mathbb{R}\mathcal{Z}_G=4$ and thus $\delta_G=4$. Their intersection at the trivial solution $\boldsymbol{\alpha}=\boldsymbol{\beta}=0$ corresponds to ordinary collapse and has codimension $\delta_G=8$.

\subsection{Class AI with threefold rotation and mirror symmetry}

Imposing $C_3$ symmetry, represented at one valley by $D(\mathcal{C}_3)=\textrm{diag}[1,e^{i2\pi/3}]$, forbids the appearance of constant off-diagonal terms, protecting immediately the semisimple nature of the node and restricting the vector space to the tuples $\{(\sigma_1,\sigma_2),(\sigma_2,-\sigma_1)\}$, so $\dim_\mathbb{R}\mathcal{V}_G=4$. Then, following the application of Eq.~\eqref{Eq:Twofold_criterion}, we get a two-dimensional manifold of nonzero nilpotent velocities with $\delta_G=2$ and one trivial cone flattening. 

With the two valleys on the $k_x$ axis, the mirror $M_x:(k_x,k_y)\mapsto(-k_x,k_y)$ exchanges them without exchanging sublattices. Its product with ordinary time reversal preserves each valley and gives
\begin{equation}
    h^*_+(k_x,k_y)=h_+(k_x,-k_y).\label{Eq:Mirror_conjugation}
\end{equation}
Following then the prescription of Eq.~\eqref{Eq:Nonspatial_symmetries}, we therefore get $v^*_x=v_x$ and $v^*_y=-v_y$. Together with $C_3$ this implies that the velocity tuple can be cast as
\begin{equation}
    (v_x,v_y)=v_\textrm{H}(\sigma_1,\sigma_2)+v_\textrm{NH}(i\sigma_2,-i\sigma_1),
\end{equation}
for $v_\textrm{H},v_\textrm{NH}\in\mathbb{R}$. This is the structure of the nonreciprocal Dirac family of Ref.~\cite{jurivcic2024yukawa}, for which $V(\mathbf{k})^2=(v_\textrm{H}^2-v_\textrm{NH}^2)|\mathbf{k}|^2I_2$, with two exceptional branches $v_\textrm{NH}=\pm v_\textrm{H}$ of codimension one plus the trivial one. Thus, this is a concrete symmetry class for which this family provides the low-energy description of the system. A physical model for this representative class is graphene's tight-binding model with nonreciprocal hopping amplitudes between nearest-neighbors~\cite{jurivcic2024yukawa}.

\subsection{Class BDI$^\dagger$}

Consider now the combined action of transpose time-reversal symmetry and conjugating particle-hole, acting on the full Bloch Hamiltonian as
\begin{equation}
\begin{split}
    H^\mathsf{T}(\mathbf{k})&=H(-\mathbf{k}), \\ 
    \sigma_3 H^*(\mathbf{k})\sigma_3&=-H(-\mathbf{k}).
\end{split}
\end{equation}
Both of them are anti-unitary operators and square to unity, therefore setting the symmetry class as BDI$^\dagger$. In the valley representation their unitary parts act as $\tau_x\otimes\sigma_0$ and $\tau_x\otimes\sigma_3$, respectively. Consequently both of them map each node to the other one, so their joint product imposes chiral symmetry at each valley as
\begin{equation}
    \sigma_3h^\dagger_+(\mathbf{k})\sigma_3=-h_+(\mathbf{k}).
\end{equation}
This symmetry differs from the sublattice symmetry of the previous sections for NH Hamiltonians, although they are equivalent to each other in the Hermitian regime.

Notably, the action of this symmetry constrains the structure of the zero-momentum Hamiltonian and the velocity operators. Explicitly,
\begin{equation}
\begin{split}
    H_+(0)&=i\gamma_0 I_2+\gamma_1\sigma_1+\gamma_2\sigma_2+i\gamma_3\sigma_3, \\ 
    v_i&=iv_{i,0} I_2+v_{i,1}\sigma_1+v_{i,2}\sigma_2+iv_{i,3}\sigma_3,
\end{split}
\label{Eq:BDI_Hamiltonian}
\end{equation}
where all the coefficients $\gamma_\alpha,v_{i,\alpha}\in\mathbb{R}$ for $\alpha=0,1,2,3$ and $i=x,y$. The eigenvalues of the zero-momentum Hamiltonian are written as $i\gamma_0\pm\sqrt{\gamma_1^2+\gamma_2^2-\gamma_3^2}$, so in order to have an ordinary node we require $\gamma_1=\gamma_2=\gamma_3=0$, as any nonzero combination of these coefficients that preserve the degeneracy will give rise to an already defective matrix. The specific value of $\gamma_0$ is irrelevant for the purposes of our analysis, as it only makes a trivial shift in the complex plane. Once these constraints have been applied, notice that there are four real-valued parameters for each velocity component, so $\dim_\mathbb{R}\mathcal{V}_G=8$.

Now, to characterize the vector space of nilpotent matrices, we notice that in order to have traceless operators, it is mandatory to set $v_{x,0}=v_{y,0}=0$, which already requires the fine tuning of two independent parameters. Applying directly Eq.~\eqref{Eq:Nilpotency_criterion} yields 
\begin{equation}
    V(\mathbf{k})^2=\sum_{i,j}(v_{i,1}v_{j,1}+v_{i,2}v_{j,2}-v_{i,3}v_{j,3})k_i k_j=0,
\end{equation}
which implies three additional real parameters, as the following parametrization of the nonzero solutions shows:
\begin{equation}
    V(\mathbf{k})=(r_x k_x+r_y k_y)(\cos\theta\sigma_1+\sin\theta\sigma_2+i\sigma_3),
\end{equation}
with $(r_x,r_y)\in\mathbb{R}^2\backslash\{0\}$ and $\theta\in[0,2\pi)$ as the independent parameters characterizing the full vector space of nilpotent velocity matrices. Hence, we have $\dim_\mathbb{R}\mathcal{Z}_G=3$, which leaves us with a total counting for the codimension $\delta_G=5$ for the exceptional collapse.

\subsection{Class BDI$^\dagger$ with crystal symmetries}

Adding now $C_3$ symmetry as in previous sections imposes severe constraints both in the constant and the linear terms of Eq.~\eqref{Eq:BDI_Hamiltonian}. Specifically, $\gamma_1=\gamma_2=0$ for the momentum-independent sector, and $v_{i,0}=v_{i,3}=0$, as much as $v_{x,1}=v_{y,2}\equiv v_1$ and $v_{x,2}=-v_{y,1}\equiv v_2$ for the linear one. Consequently, the number of node constraints reduces to 1, $\gamma_3=0$, and the dimension of the vector space for the velocity operators gives $\dim_\mathbb{R}\mathcal{V}_G=2$ right away. Then, a direct calculation gives $V(\mathbf{k})^2=(v_1^2+v_2^2)|\mathbf{k}|^2 I_2$, which only admits the trivial solution $v_1=v_2=0$, ruling out the possibility of a cone flattening with exceptional nature, with codimension 2. 

Therefore, any additional symmetry can at most reduce the number of tuning parameters needed to reach the trivial solution, which can be done either by reducing the number of node conditions or by constraining the velocity parameters in terms of spatial symmetries. For instance, adding at this point the mirror symmetry $M_x$, and combining it with the transpose time-reversal symmetry yields an additional transformation that leaves each node invariant as
\begin{equation}
    h_+(k_x,k_y)=h^\mathsf{T}_+(k_x,-k_y).
\label{Eq:C2T_Symmetry}
\end{equation}
Of course, this does not affect the momentum independent sector, but it does impose $v_2=0$. Thus, the velocity can be trivially tuned to zero by setting one parameter, $v_1$, so $\delta_G=1$. However, since there is no new node constraint, we still need to impose $\gamma_3=0$ in order to have a semisimple node. Staggered gain and loss can respect these symmetries, but its coefficient $\gamma_3$ must vanish at the semisimple node considered here.

\bibliography{Bibliography}

\end{document}